\documentclass[aps,pra,superscriptaddress,reprint,twocolumn,amsmath,amssymb,notitlepage,longbibliography,floatfix]{revtex4-2}
\usepackage{graphicx}
\usepackage{amsmath,amssymb}
\usepackage{physics}
\usepackage{braket}
\usepackage[dvipsnames]{xcolor}
\usepackage{tikz}
\usetikzlibrary{arrows.meta,positioning,decorations.pathreplacing,shapes.geometric,calc}

\usepackage[colorlinks=true,linkcolor=blue,citecolor=blue,urlcolor=blue]{hyperref}

\newcommand{\daux}{d_{\mathrm{aux}}}
\newcommand{\dsys}{d_{\mathrm{sys}}}
\newcommand{\dtw}{\Delta t_{w}}
\newcommand{\dttn}{\Delta t_{\mathrm{tn}}}
\newcommand{\ps}{\,\mathrm{ps}}
\newcommand{\pps}{\,\mathrm{ps}^{-1}}
\newcommand{\avB}{\langle B\rangle}

\begin{document}

\title{Exact quantum-pulse scattering and time-delayed feedback for quantum emitters with non-Markovian phonon baths}

\author{Matias Bundgaard-Nielsen}
\email{matbu@dtu.dk}
\affiliation{Department of Electrical and Photonics Engineering, Technical University of Denmark,
Building 343, 2800 Kongens Lyngby, Denmark}
\affiliation{NanoPhoton - Center for Nanophotonics, Technical University of Denmark, Building 343,
2800 Kongens Lyngby, Denmark}
\author{Jake Iles-Smith}
\affiliation{School of Mathematical and Physical Sciences, The University of Sheffield, Western
Bank, Sheffield, S10 2TN, United Kingdom}
\author{Stephen Hughes}
\affiliation{Department of Physics, Engineering Physics and Astronomy, Queen's University,
Kingston ON K7L 3N6, Canada}

\begin{abstract}
Solid-state emitters in waveguides can generate and manipulate individual photons for photonic quantum technologies, but their coupling to lattice vibrations reshapes the quantum state of the outgoing light.
To predict this state, we develop a numerically exact tensor-network method that combines a time-bin matrix product representation of the waveguide density matrix with a uniform phonon process tensor. The method resolves the full outgoing state for single- and few-photon inputs and includes time-delayed optical feedback.
We use the method to show how the phonon memory time governs both the enhancement of photon emission by delayed feedback and the scattering of few-photon pulses.
In a mirror-terminated waveguide, constructive feedback selectively enhances the zero-phonon line when the round-trip delay exceeds the phonon memory time, increasing the photon indistinguishability from 0.81 to 0.90 at 4\,K without filtering or added loss.
For single-photon subtraction from Fock pulses with up to six photons, only the zero-phonon line couples coherently to the pulse, which lengthens the optimal pulse by about 11\% at 4\,K and 60\% at 20\,K.
At 4\,K, phonon sideband emission and excitation-induced dephasing leave a fidelity error of about 1\% after pulse optimization, a floor that, unlike the phonon-free error, does not decrease with photon number.
For few-photon pulses as short as the phonon memory time, the lattice can no longer follow the field, and the coupling renormalization largely disappears, while the phonon-induced fidelity error remains.
The general framework provides a microscopic basis for designing solid-state photonic devices and assessing the errors they pass on to subsequent operations in a quantum circuit.

\end{abstract}

\maketitle

\section{Introduction}

\begin{figure*}[t]
\centering
\resizebox{\textwidth}{!}{%
\begin{tikzpicture}[
  bin/.style={draw, circle, minimum size=4.6mm, inner sep=0pt, fill=blue!8},
  cur/.style={draw, circle, minimum size=4.6mm, inner sep=0pt, fill=blue!30},
  fbb/.style={draw, circle, minimum size=4.6mm, inner sep=0pt, fill=violet!30},
  emi/.style={draw, rectangle, minimum size=7mm, inner sep=0pt, fill=orange!25, thick},
  sml/.style={draw, rectangle, minimum size=4mm, inner sep=0pt, fill=orange!25},
  pt/.style={draw, rectangle, rounded corners=1.5pt, minimum width=6mm, minimum height=5.5mm,
             inner sep=0pt, fill=teal!15},
  bnd/.style={draw, circle, minimum size=3mm, inner sep=0pt, fill=teal!45},
  lab/.style={font=\normalsize},
  >=Stealth, font=\normalsize]
  \begin{scope}[xshift=0cm]
  \node[font=\normalsize\bfseries] at (-0.1,1.45) {(a)};
  \node[fbb] (ao1) at (0.3,0) {};
  \foreach \i/\x in {2/0.95, 3/1.6} \node[bin] (ao\i) at (\x,0) {};
  \node[emi] (as) at (2.5,0) {$\rho_s$};
  \node[cur] (ak) at (3.4,0) {$k$};
  \foreach \i/\x in {1/4.05, 2/4.7, 3/5.35} \node[bin] (ai\i) at (\x,0) {};
  \draw (ao1)--(ao2)--(ao3)--(as)--(ak)--(ai1)--(ai2)--(ai3);
  \draw[dashed] (ai3) -- ++(0.45,0);
  \draw[dashed] (ao1) -- ++(-0.45,0);
  \node[lab, above] at (1.275,0.02) {$\chi$};
  \draw[rounded corners=2pt, red!70!black, thick] (2.02,-0.45) rectangle (3.75,0.45);
  \node[lab, red!70!black] at (2.88,0.72) {$\mathcal{W}_k$};
  \draw[->, dashed, violet!80!black] (ao1.north) to[bend left=35] node[lab, above, pos=0.45] {$k{-}l$ (mirror)} (2.2,0.47);
  \draw[<->, gray!70!black] (as.south) to[bend right=50] node[lab, below] {swap} (ak.south);
  \node[lab, align=center] at (0.95,-0.95) {output bins\\(stored)};
  \node[lab, align=center] at (4.7,-0.95) {input bins\\(pulse)};
  \draw[->, gray!70!black] (5.6,0.55) -- (4.05,0.55);
  \end{scope}
  \begin{scope}[xshift=6.6cm]
  \node[font=\normalsize\bfseries] at (-0.1,1.45) {(b)};
  \foreach \j/\x in {1/0.75, 2/1.55, 3/2.35, 4/3.15, 5/3.95} {
    \node[sml] (e\j) at (\x,0.55) {};
    \node[pt] (f\j) at (\x,-0.4) {$f$};
    \draw (e\j) -- (f\j);
  }
  \foreach \j/\k in {1/2, 2/3, 3/4, 4/5} \draw[->] (e\j) -- (e\k);
  \draw[->, dashed] (e5) -- ++(0.65,0);
  \node[lab, above] at (e1.north) {emitter};
  \draw[|<->|, gray!70!black] (2.35,1.0) -- node[lab, above, black] {$\dttn$} (3.15,1.0);
  \node[bnd] (vl) at (0.0,-0.4) {};
  \node[bnd] (vr) at (4.7,-0.4) {};
  \node[lab, below] at (vl.south) {$v_l$};
  \node[lab, below] at (vr.south) {$v_r$};
  \draw[very thick, teal!70!black] (vl)--(f1)--(f2)--(f3)--(f4)--(f5)--(vr);
  \draw[teal!50!black, thin] (1.95,-0.45) -- (1.95,-0.82);
  \node[lab, teal!50!black, below] at (1.95,-0.78) {$\daux$};
  \draw[->, gray!70!black] (0.75,-1.45) -- (3.95,-1.45) node[lab, right, black] {time};
  \end{scope}
  \begin{scope}[xshift=12.5cm]
  \node[font=\normalsize\bfseries] at (-0.1,1.45) {(c)};
  \foreach \i/\x in {1/0.3, 2/0.95, 3/1.6} \node[bin] (co\i) at (\x,0) {};
  \node[emi] (cs) at (2.5,0) {$\rho_s$};
  \node[cur] (ck) at (3.4,0) {$k$};
  \foreach \i/\x in {1/4.05, 2/4.7, 3/5.35} \node[bin] (ci\i) at (\x,0) {};
  \draw (co1)--(co2)--(co3)--(cs)--(ck)--(ci1)--(ci2)--(ci3);
  \draw[dashed] (ci3) -- ++(0.45,0);
  \draw[dashed] (co1) -- ++(-0.45,0);
  \draw[rounded corners=2pt, red!70!black, thick] (2.02,-0.45) rectangle (3.75,0.45);
  \node[lab, red!70!black] at (2.88,0.72) {$\mathcal{W}_k$};
  \draw[->, gray!70!black] (5.6,0.55) -- (4.05,0.55);
  \node[lab, align=center] at (0.5,-0.95) {output bins\\(stored)};
  \node[lab, align=center] at (4.85,-0.95) {input bins\\(pulse)};
  \node[pt, minimum width=9mm] (cP) at (2.5,-1.4) {$\mathcal{P}_{1/2}$};
  \draw[very thick, teal!70!black] (cs.south) -- (cP.north)
        node[pos=0.62, left=1pt, lab, teal!50!black] {$\daux$};
  \draw[very thick, teal!70!black] (cP.south) -- ++(0,-0.3);
  \draw[<->, gray!70!black] ($(cs.south)+(0.15,0)$) to[bend right=50] node[lab, below] {swap} (ck.south);
  \node[lab, right] at (2.7,-1.95) {$\mathcal{U}_k=\mathcal{P}_{1/2}\,\mathcal{W}_k\,\mathcal{P}_{1/2}$};
  \end{scope}
\end{tikzpicture}}
\caption{
Tensor networks used in this work. (a)~Density-matrix time-bin MPS of the waveguide. Each circle holds the vectorized density matrix of one time bin, and neighboring sites are connected by bonds of dimension at most $\chi$. The bins of the input pulse move toward the emitter $\rho_s$ (arrow) and interact with it one at a time. In step $k$, the waveguide step $\mathcal{W}_k$ acts on the emitter and bin $k$, after which a swap gate moves bin $k$ to the output side, where it is stored. With a mirror (Sec.~\ref{sec:feedback}), the bin $k-l$ emitted a round trip $\tau=l\dtw$ earlier (violet) is moved next to the emitter before $\mathcal{W}_k$ and back afterwards. (b)~Process tensor of the phonon bath. The emitter evolves from left to right in steps of $\dttn$. Each tensor $f$ couples the emitter at one time step to the bath, and the bonds of dimension $\daux$ between neighboring tensors carry the memory of the bath. The chain is closed by the boundary vectors $v_l$ and $v_r$. (c)~Fused network. The emitter tensor of (a) carries the open bond of the process tensor of (b) as an additional leg of dimension $\daux$ (green), which also moves with the emitter in the swap. The half step $\mathcal{P}_{1/2}$ of phonon evolution contracts the emitter and this leg with the next $m/2$ tensors $f$ of (b). The outgoing bond of the last $f$ is the new open leg of the emitter. One step consists of $\mathcal{P}_{1/2}$, the waveguide step $\mathcal{W}_k$ of (a), which acts as the identity on the auxiliary leg, and a second $\mathcal{P}_{1/2}$, Eq.~\eqref{eq:strang}.\label{fig:sketch}
}
\end{figure*}
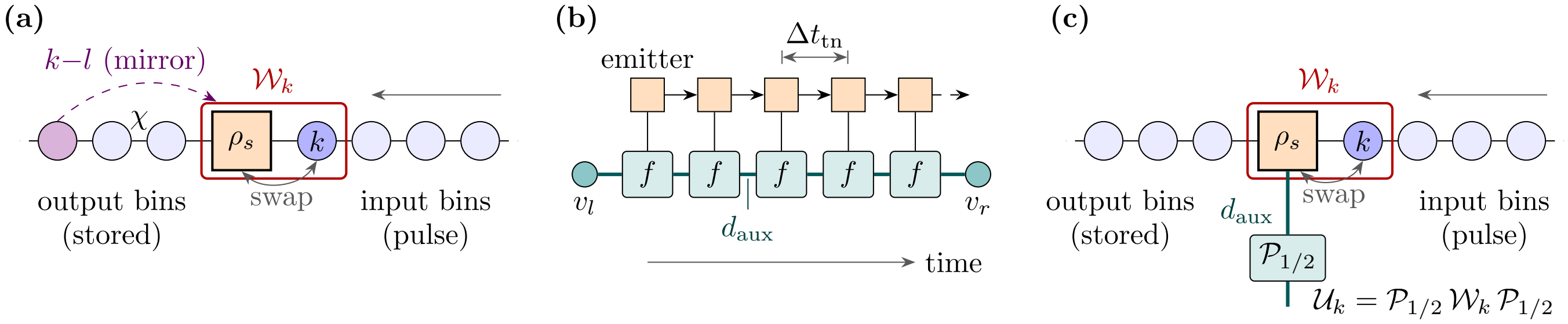

A quantum emitter coupled to a nanophotonic waveguide can mediate interactions between individual photons~\cite{Lodahl2015,Lodahl2017}. Semiconductor quantum dots (QDs) provide an efficient solid-state implementation, with near-unity coupling to the guided mode in suitable nanophotonic structures~\cite{Arcari2014,Kirsanske2017,Patel2026NatCommun}. Efficient light--matter interfaces support bright single-photon sources~\cite{Tomm2021} and few-photon nonlinearities~\cite{LeJeannic2022,Tomm2023}, and have been proposed for operations such as removing a single photon from a multiphoton pulse~\cite{Lund2024}. In all cases, performance depends on the quantum state of the light delivered to the next operation, including its coherence and its occupation of the modes used by the circuit. For solid-state emitters, these properties are shaped by interactions with the host lattice.

In self-assembled QDs, an optical excitation displaces the surrounding lattice, which couples the emitter to longitudinal acoustic phonons. This coupling splits the emission into a sharp zero-phonon line (ZPL) and a broad phonon sideband (SB)~\cite{Krummheuer2002,Ramsay2010PRLa,Ramsay2010PRLb,IlesSmith2017PRB,Nazir2016}. The lattice keeps a memory of the optical transition for a few picoseconds, typically a small fraction of the emitter's radiative lifetime~\cite{IlesSmith2017,Denning2020PhononSources}.
Even on this short timescale, the lattice response changes the coherent light--matter interaction.
For a classical drive, polaron theory describes this change via a renormalized Rabi frequency and additional decoherence due to excitation-induced dephasing (EID)~\cite{McCutcheon2010NJP,Roy2011PRX,Nazir2016}.
When a quantized pulse scatters from the emitter, correlations with the phonon bath can leave the outgoing light in a mixed state.
A microscopic scattering theory must therefore recover the full outgoing density matrix to describe how phonons redistribute light in frequency and alter coherence across the scattered pulse.

The quantum dynamics of the propagating light and the phonon bath have largely been studied within separate theoretical frameworks.
Time-bin tensor networks and virtual-cavity methods describe quantized pulses and resolve the temporal structure of the scattered field~\cite{Pichler2016,Regidor2021,Kiilerich2019,Kiilerich2020QuantumRadiation,Christiansen2023PRA}.
These approaches typically represent phonons by a phenomenological Markovian pure-dephasing rate~\cite{Crowder2024PRA,Bundgaard-Nielsen2026DecoherenceStates,Vodenkova2024,Kozma2026arXiv}, reducing their effect to a local-in-time decay of optical coherence. This discards the phonon-assisted energy exchange that produces the sideband and the finite-time lattice response that renormalizes the coherent light--matter coupling. Path-integral and process-tensor methods treat the non-Markovian phonon dynamics nonperturbatively. In their usual reduced-emitter formulations, however, the incident pulse enters as a classical drive, and the propagating optical field is traced out~\cite{Strathearn2018,Jorgensen2019,Cygorek2022,Link2024,Richter2022}. Numerically exact calculations have also captured the interplay of acoustic phonons and short-delay optical feedback for an initially excited emitter~\cite{Kaestle2021}. These formulations resolve the phonon-dressed emitter dynamics and selected optical observables, but do not give the full quantum state of the outgoing field for a quantized input pulse. The outstanding challenge is to compute the full outgoing photonic density matrix for single- and few-photon inputs while treating the phonon bath nonperturbatively and keeping the optical field over feedback delays that can far exceed the phonon memory time.

Here we meet this challenge by combining a density-matrix time-bin matrix product state (MPS) for the waveguide~\cite{Regidor2026,Bundgaard-Nielsen2026DecoherenceStates} with a uniform phonon process tensor constructed using uniTEMPO~\cite{Link2024,Garbellini2026arXiv}.
The emitter tensor of the time-bin MPS thus carries an additional auxiliary bond that encodes the phonon memory. The optical time bins track the propagating quantum field and can couple back to the emitter after a round-trip delay.
Storing the two memories separately allows the calculation to accommodate long feedback delays and describe the full outgoing multiphoton density matrix. To our knowledge, this is the first numerically exact formalism to recover the full outgoing photonic density matrix for quantized input pulses while treating a non-Markovian phonon bath exactly. This provides a microscopic basis for modeling solid-state emitters as components of photonic circuits. The outgoing state has the temporal-mode structure, coherence, and multiphoton correlations needed to predict how phonon-induced changes at one device affect subsequent interference, scattering, and measurement.

We use the method to show how the phonon memory time shapes both photon emission under optical feedback and the scattering of few-photon pulses. In a mirror-terminated waveguide, constructive feedback selectively enhances the ZPL once the round-trip delay exceeds the phonon memory time. At these delays, the ZPL remains coherent with its reflection while the sideband coherence has decayed. This raises photon indistinguishability from 0.81 to 0.90 at 4\,K without spectral filtering or added loss. At shorter delays, the feedback also enhances the sideband, leaving little gain in indistinguishability. The crossover is captured by a simple expression in terms of the phonon correlation function, which gives a design rule for cavity-free, frequency-selective Purcell enhancement.

For single-photon subtraction from Fock pulses containing up to six photons~\cite{Lund2024}, the phonon memory time instead sets the scale against which to compare the incident pulse duration. For pulses longer than this time, the optimal duration is set by the coherent radiative rate $\avB^2\Gamma$, where $\Gamma$ is the bare waveguide decay rate and $\avB^2$ is the ZPL weight. This is the quantum-pulse counterpart of the polaron renormalization of the Rabi frequency, and it increases the optimal pulse duration by about 60\% at 20\,K. At 4\,K, sideband emission and EID leave about 1\% fidelity error in the transmitted state after pulse optimization, with little variation across the photon numbers studied. As the pulse duration falls below the phonon memory time, the coupling renormalization largely disappears, and the optimal duration approaches the bare-emitter value, while a phonon-induced fidelity error remains. The full scattered state thus gives access to both the pulse correction and the residual error in the state passed to the next operation.

This paper is organized as follows. We introduce the model and tensor-network construction in Secs.~\ref{sec:method} and \ref{sec:numerics}, and benchmark the method against the independent-boson emission spectrum in Sec.~\ref{sec:spectrum}. Sections~\ref{sec:feedback} and \ref{sec:subtraction} present the feedback and photon-subtraction results, respectively.

\section{Theory and Models}
\label{sec:method}

\subsection{Hamiltonian}
We consider a two-level emitter (TLE) with ground state $\ket{g}$ and excited state $\ket{e}$, coupled to the right- and left-propagating modes of a waveguide and linearly to a bath of acoustic phonons, see Figs.~\ref{fig:spectrum}(a), \ref{fig:feedback}(a) and \ref{fig:subtraction}(a). In a frame rotating at the carrier frequency $\omega_L$ of the input pulse, and in the rotating-wave approximation for the emitter--waveguide coupling, the Hamiltonian is ($\hbar=1$)
\begin{align}
  H ={}& (\omega_0+R-\omega_L)\,\sigma^\dagger\sigma + \sum_{j=R,L}\int\! d\omega\,\omega\, b_j^\dagger(\omega)b_j(\omega)
  \nonumber\\
  &+ \sum_{j=R,L}\sqrt{\tfrac{\Gamma_j}{2\pi}}\int\! d\omega \left[\sigma^\dagger b_j(\omega) + \sigma b_j^\dagger(\omega) \right]
  \nonumber\\
  &+ \sum_k \nu_k a_k^\dagger a_k + \sigma^\dagger\sigma\sum_k g_k\left(a_k + a_k^\dagger\right),
  \label{eq:H}
\end{align}
where $\sigma=\ket{g}\bra{e}$ is the lowering operator of the emitter, $\omega_0$ is its transition frequency, $R$ is the polaron shift discussed in Sec.~\ref{sec:phonons}, and $b_R(\omega)$ [$b_L(\omega)$] annihilates a photon in the right- [left-]propagating waveguide mode, with $[b_j(\omega),b_{j'}^\dagger(\omega')]=\delta_{jj'}\delta(\omega-\omega')$. The emitter decays into the two directions with the rates $\Gamma_R$ and $\Gamma_L$, and $\Gamma=\Gamma_R+\Gamma_L$ is its total decay rate into the waveguide.

In the rotating frame, $\omega$ is the detuning of the waveguide mode from the carrier, so that its lab-frame frequency is $\omega_L+\omega$. As is standard in waveguide QED~\cite{Ciccarello2018CollisionOptics,Pichler2016,Regidor2021}, we take the coupling and the group velocity $v_g$ of the waveguide to be constant over the bandwidth of the pulses and of the emission, which is the first Markov approximation, and extend the frequency integrals to $(-\infty,\infty)$. Our method is numerically exact within this approximation. We also assume that the emitter couples only to the waveguide, i.e., a coupling efficiency $\beta=1$. Emission into other modes, as well as other Markovian decoherence such as pure dephasing, can be added as Lindblad terms (Sec.~\ref{sec:waveguide}). Finally, $a_k$ annihilates a phonon of frequency $\nu_k$, which couples to the emitter with strength $g_k$. The phonon coupling is characterized by the spectral density $J(\nu)=\sum_k g_k^2\delta(\nu-\nu_k)$, for which we use the super-Ohmic form of deformation-potential coupling in QDs~\cite{Krummheuer2002,Nazir2016},
\begin{equation}
  J(\nu) = \alpha\,\nu^3 e^{-\nu^2/\nu_c^2},
  \label{eq:J}
\end{equation}
where $\alpha$ sets the coupling strength, and the cutoff frequency $\nu_c\sim v_s/d$ is set by the confinement length $d$ of the electron and hole in the QD and the speed of sound $v_s$~\cite{Nazir2016}.

We consider two configurations of the emitter and the waveguide. In Secs.~\ref{sec:spectrum} and \ref{sec:subtraction}, the emitter is chirally coupled to the waveguide, $\Gamma_R=\Gamma$ and $\Gamma_L=0$, see Figs.~\ref{fig:spectrum}(a) and \ref{fig:subtraction}(a). Such unidirectional coupling is obtained by design for a QD transition between states of well-defined spin, which has a circularly polarized dipole, at a position where the guided mode is circularly polarized~\cite{PhysRevLett.115.153901,Lodahl2017}. Each part of the field then interacts with the emitter only once and propagates away. The waveguide thus has no memory, and all memory effects in the emitter dynamics come from the phonon bath. In Sec.~\ref{sec:feedback}, the emitter instead couples symmetrically to the two directions, $\Gamma_R=\Gamma_L=\Gamma/2$, and the waveguide is terminated by a mirror at the distance $L$ to the left of the emitter, see Fig.~\ref{fig:feedback}(a). The light emitted toward the mirror returns after the round-trip time $\tau=2L/v_g$ with the round-trip phase $\phi_M$ and interacts with the emitter a second time. This time-delayed feedback gives the waveguide a memory and makes the photonic environment non-Markovian as well~\cite{Carmele2013PRL,Pichler2016,Regidor2021}. In Sec.~\ref{sec:waveguide}, we show how the mirror and the feedback enter the time-bin description.

\subsection{Phonon bath}
\label{sec:phonons}
Before presenting the numerical methods, we briefly discuss the known physics of
how QD states couple to phonons. Because the phonons couple to the excited-state projector $\sigma^\dagger\sigma$, they conserve the excitation number of the emitter and the photon number of the waveguide.
However, they renormalize the optical transition (the polaron shift), produce the phonon sideband in emission, and, under strong driving, cause EID, a drive-dependent damping of the Rabi oscillations of the emitter~\cite{Ramsay2010PRLa,Roy2011PRL,Ulrich2011PRL}.

As stated earlier, the phonons shift the transition frequency by $-R$, the polaron shift, with $R=\int_0^\infty d\nu\,J(\nu)/\nu$. The term $R\,\sigma^\dagger\sigma$ in Eq.~\eqref{eq:H} compensates this shift, so that $\omega_0$ is the frequency of the ZPL, the
sharp resonance line observed in experiments. In all our simulations, the carrier frequency of the pulses, and thus of the rotating frame, is resonant with the ZPL, $\omega_L=\omega_0$.

When the emitter is excited or relaxes, the lattice is displaced, which is described by the displacement operators $B_\pm=\exp[\pm\sum_k(g_k/\nu_k)(a_k^\dagger-a_k)]$~\cite{Nazir2016}. Their thermal average $\avB=\expval{B_\pm}$ sets the fraction of the emission that goes into the ZPL,
\begin{equation}
  \avB^2 = \exp\!\left[-\int_0^\infty\! d\nu\,\frac{J(\nu)}{\nu^2}\coth\!\left(\frac{\nu}{2k_BT}\right)\right],
  \label{eq:B}
\end{equation}
which we call the ZPL weight, also known as the Debye--Waller factor. The SB has the weight $1-\avB^2$, which is the fraction of the photons that are emitted together with the emission or absorption of phonons. The thermal average $\avB$ itself reduces the Rabi frequency of a classical drive from $\Omega$ to $\avB\Omega$~\cite{Nazir2016,Roy2011PRX}, and we will see in Sec.~\ref{sec:subtraction} that the same reduction applies to quantum pulses, which to our knowledge has not been shown before.

Throughout, we use $\alpha=0.1\,\mathrm{ps}^2$ and $\nu_c=1\pps$, and we consider $T=4$\,K and $T=20$\,K, for which $\avB^2=0.90$ and $\avB^2=0.63$, respectively. Parameter sets fitted to or used for InGaAs QDs span $\alpha=0.03$--$0.15\,\mathrm{ps}^2$ and $\nu_c=1.3$--$2.2\pps$~\cite{Nazir2016,PhysRevB.83.165313,Weiler2012PRB,Ulhaq2013OE,Gustin2021PRR}, giving $\avB^2$ between $0.63$ and $0.92$ at $4$\,K, so our coupling is within this range. We use $\Gamma=0.01\pps$, which corresponds to a lifetime of $100\ps$. The radiative decay is thus much slower than the phonon memory, which lasts a few $1/\nu_c$. Equation~\eqref{eq:J} is the spectral density of bulk acoustic phonons. In nanobeam and photonic-crystal waveguides, the phonons are partly confined, which modifies $J(\nu)$ at low frequencies~\cite{Tighineanu2018PRL,FerreiraNeto2024PRB,Dreessen2019QST}. Our method accepts any $J(\nu)$, so such effects can be included directly.

\section{Numerically exact methods}
\label{sec:numerics}
Our method combines two tensor networks, each of which is exact for one of the two environments. In Sec.~\ref{sec:waveguide}, the waveguide is divided into time bins that interact with the emitter one at a time, and the joint state of the emitter and all bins is stored as a matrix product state (MPS). In Sec.~\ref{sec:pt}, the effect of the phonons on the emitter is written as a process tensor, a chain of identical tensors that couple only to the emitter. In Sec.~\ref{sec:fusion}, we fuse the two networks at the emitter, so that a single simulation gives the full multi-photon output state with an exact phonon bath.

\subsection{Density-matrix time-bin MPS for the waveguide}
\label{sec:waveguide}
We first consider the waveguide part of Eq.~\eqref{eq:H} for the chirally coupled emitter, $\Gamma_R=\Gamma$ and $\Gamma_L=0$, where only the right-propagating field couples to the emitter, and we write $b\equiv b_R$. In the interaction picture with respect to the free waveguide modes, the emitter--waveguide coupling becomes~\cite{Ciccarello2018CollisionOptics,Bundgaard-Nielsen2026DecoherenceStates}
\begin{align}
  H_{W}(t)&=\sqrt{\Gamma}\left[\sigma^\dagger b(t)+\sigma b^\dagger(t)\right],\nonumber\\
  b(t)&=\frac{1}{\sqrt{2\pi}}\int\! d\omega\, b(\omega)e^{-i\omega t},
  \label{eq:Ht}
\end{align}
where $[b(t),b^\dagger(s)]=\delta(t-s)$. At each time, the emitter thus interacts with a single field mode $b(t)$. The density matrix $\rho$ of the emitter and the waveguide evolves with the propagator $U(0,t)=\mathcal{T}e^{\int_0^t ds\,\mathcal{L}(s)}$, where $\mathcal{T}$ is the time-ordering operator and $\mathcal{L}(t)\rho=-i[H(t),\rho]+\mathcal{D}[\rho]$ contains the Hamiltonian and any Lindblad dissipators $\mathcal{D}$ acting on the emitter. We divide time into steps $t_k=k\dtw$, so that the propagator factorizes into $U(0,t)=\mathcal{W}_n\cdots\mathcal{W}_2\mathcal{W}_1$ with $\mathcal{W}_k=\mathcal{T}e^{\int_{t_{k-1}}^{t_k}ds\,\mathcal{L}(s)}$. To first order in $\dtw$, the field enters $\mathcal{W}_k$ only through the time-bin operator
\begin{equation}
  b_k=\frac{1}{\sqrt{\dtw}}\int_{t_{k-1}}^{t_k}\!dt\, b(t),\qquad [b_k,b_{k'}^\dagger]=\delta_{kk'},
  \label{eq:bk}
\end{equation}
so that each step, $\mathcal{W}_k=\exp(\mathcal{L}_k\dtw)$, is an interaction of the emitter with one time bin~\cite{Pichler2016,WaveguideQED2025,Bundgaard-Nielsen2026DecoherenceStates}, see Fig.~\ref{fig:sketch}(a). Here, $\mathcal{L}_k$ is the Liouvillian generated by $\mathcal{D}$ and
\begin{equation}
  H_k = \sqrt{\frac{\Gamma}{\dtw}}\left(\sigma^\dagger b_k + \sigma b_k^\dagger\right)
  + (\omega_0+R-\omega_L)\,\sigma^\dagger\sigma.
  \label{eq:Wk}
\end{equation}
Since the coupling is chiral, each time bin interacts with the emitter only once. It arrives from the input side, interacts with the emitter during one time step, and then propagates away as part of the output field.

With the mirror of Sec.~\ref{sec:feedback}, the emitter couples to both directions, but the mirror turns the left-propagating field into the right-propagating one. The waveguide can therefore be unfolded at the mirror into a single chiral channel $b(t)$ that passes the emitter twice~\cite{Dorner2002,Pichler2016,Regidor2021}: first as the left-propagating field, with the rate $\Gamma_L$, and a round trip $\tau$ later, after the reflection, as the right-propagating field, with the rate $\Gamma_R$. Assuming the mirror is lossless and that the coupling and $v_g$ are constant over the bandwidth (Sec.~\ref{sec:method}), the field at the second pass is the field of the first pass, delayed by $\tau$ and multiplied by $e^{i\phi_M}$. Here, $\phi_M$ is the phase that light at the carrier frequency picks up during the round trip, including the reflection at the mirror. The coupling of Eq.~\eqref{eq:Ht} then becomes ($\Gamma_L=\Gamma_R=\Gamma/2$):
\begin{align}
  H_k ={}& \sqrt{\frac{\Gamma}{2\dtw}}\left[\sigma^\dagger\left(b_k + e^{i\phi_M}b_{k-l}\right) + \mathrm{H.c.}\right]
  \nonumber\\
  &+ (\omega_0+R-\omega_L)\,\sigma^\dagger\sigma ,
  \label{eq:Hkfb}
\end{align}
which couples the emitter to the field at two times and is the origin of the memory of the waveguide. In the time-bin picture, $b(t-\tau)$ is the bin $k-l$, with $l=\tau/\dtw$, which interacted with the emitter $l$ steps earlier and has now returned from the mirror.

Following Ref.~\cite{Bundgaard-Nielsen2026DecoherenceStates}, we work with density matrices rather than wave functions. The density matrix of every site is flattened into a vector, so that a site of local dimension $d$ becomes a vector of dimension $d^2$. For the emitter, $d=\dsys=2$, and for a time bin, $d=d_t$ is the number of photon-number states we keep per bin, which we call the bin cutoff. The joint state of the emitter and all time bins is then written as an MPS, a chain of tensors with one tensor per site, in which neighboring tensors are connected by a bond. The bonds carry the correlations between the parts of the chain on either side, that is, the temporal correlations of the emitted field and its correlations with the emitter. The dimension of a bond is the number of states needed to describe these correlations, and it sets the cost of the simulation.

A single time step consists of three operations~\cite{Pichler2016,Regidor2021,Bundgaard-Nielsen2026DecoherenceStates,Regidor2026}. First, $\mathcal{W}_k$ acts on the emitter and bin $k$. Second, a swap gate exchanges the positions of the emitter and bin $k$ in the chain, so that bin $k$ joins the output field and the emitter is next to bin $k+1$ for the following step. Third, the two-site tensor of bin $k$ and the emitter is split again by a singular value decomposition (SVD), which truncates the bond between them. We keep the singular values $s_j\ge\varepsilon_{\mathrm{rel}}\sum_i s_i$ with $\varepsilon_{\mathrm{rel}}=10^{-8}$, but at most $\chi$ of them, so that $\chi$ is the largest bond dimension of the waveguide MPS. Since the coupling to the waveguide and to the phonons conserves the number of excitations, this SVD can be done block by block, which makes it much cheaper (Appendix~\ref{app:method}). With the mirror, the returning bin $k-l$ is first moved next to the emitter by a sequence of swaps, $\mathcal{W}_k$ then acts on the emitter and both bins, and bin $k-l$ is moved back afterwards~\cite{Regidor2021,Bundgaard-Nielsen2026DecoherenceStates,Regidor2026}. Each of these swaps is also followed by an SVD. Because the density matrix is propagated, Markovian decoherence of the emitter, such as emission into modes other than the waveguide, pure dephasing or incoherent pumping, enters as a local Lindblad term $\mathcal{D}$ at the emitter site~\cite{Bundgaard-Nielsen2026DecoherenceStates}. The ZPL-loss model of Sec.~\ref{sec:subtraction} is of this type. An $N$-photon Fock pulse with envelope $\xi(t)$ enters as an exact MPS of bond dimension $N+1$.

\subsection{Process tensor for the phonon bath}
\label{sec:pt}

Tracing out the phonons from Eq.~\eqref{eq:H} gives the emitter a memory, so that its evolution at a given time depends on its state at earlier times, within the memory time of the bath. Since the bath starts in thermal equilibrium and couples linearly to the emitter, this memory is described exactly by the Feynman--Vernon influence functional, which couples the emitter at all pairs of times through the bath correlation function~\cite{MakriTensorTheory1995,MakriTensorTheory1995b,Strathearn2018}.

Discretized with a time step $\dttn$ and truncated at a memory time $t_{\mathrm{cut}}$, the influence functional becomes a tensor network with one tensor per time step~\cite{Strathearn2018,Jorgensen2019}. Since this network does not depend on the system, the evolution of the emitter in each time step can be inserted afterwards, as an input, and the network then returns the reduced dynamics of the emitter. A tensor network used in this way is called a process tensor~\cite{Jorgensen2019,Cygorek2022}. Link \textit{et al.}~\cite{Link2024} showed that for a bath in a stationary state, the tensors of this network can all be chosen identical, so that the process tensor becomes a uniform, infinite MPS, see Fig.~\ref{fig:sketch}(b). We construct it with their uniform TEMPO (uniTEMPO) algorithm~\cite{Link2024,Garbellini2026arXiv}, which uses infinite time-evolving block decimation (iTEBD). Each tensor $f$ has one leg that connects to the emitter at its time step, and two bond legs that connect it to the tensors of the previous and the next time step. These bonds carry the memory of the bath, that is, the information that the bath remembers of the past evolution of the emitter. The algorithm compresses them to a dimension $\daux$ by discarding the smallest singular values, up to a relative weight $\varepsilon_{\mathrm{PT}}$. The chain is closed by the boundary vectors $v_l$ and $v_r$.

When we evolve the emitter with the process tensor, the emitter state is carried together with the open bond of the chain, so that instead of a single density matrix, we propagate $\daux$ of them, one for each value of the bond index. The process tensor is exact for the linear coupling of Eq.~\eqref{eq:H} at any coupling strength and temperature, up to its three convergence parameters $\dttn$, $t_{\mathrm{cut}}$ and $\varepsilon_{\mathrm{PT}}$. We use $\dttn=0.01\ps$, $t_{\mathrm{cut}}=10\ps$ and $\varepsilon_{\mathrm{PT}}=10^{-10}$, which gives $\daux=19$ at $T=4$\,K and $\daux=23$ at $T=20$\,K. Thus, a memory of $10^3$ time steps is compressed into a bond of dimension about $20$.

\subsection{Fusing the two networks}
\label{sec:fusion}\label{sec:observables}
The process tensor compresses the phonon memory into a single uniform chain, which, seen from the waveguide, only enlarges the emitter site. This makes it possible to combine it with the time-bin MPS of the waveguide. This gives a single simulation that contains quantized multi-photon input pulses, the full multi-photon output state, an exact non-Markovian phonon bath and time-delayed feedback, a combination that, to our knowledge, no existing exact method offers.

In practice, the two networks are joined at the emitter site, see Fig.~\ref{fig:sketch}(c). The emitter tensor of the waveguide MPS carries the open bond of the process tensor as an additional leg, which enlarges its dimension from $\dsys^2=4$ to $\dsys^2\daux$. A full time step of length $\dtw$ is then split into a phonon part and a waveguide part with a symmetric second-order Trotter (Strang) splitting,
\begin{equation}
  \mathcal{U}_k = \mathcal{P}_{1/2}\,\mathcal{W}_k\,\mathcal{P}_{1/2},
  \label{eq:strang}
\end{equation}
where $\mathcal{W}_k$ is the waveguide step of Eq.~\eqref{eq:Wk} and $\mathcal{P}_{1/2}$ is half a step of phonon evolution. In $\mathcal{P}_{1/2}$, the enlarged emitter tensor is contracted with $m/2$ consecutive tensors $f$, with $m=\dtw/\dttn$, which evolves the emitter and the phonon memory by $\dtw/2$. Both $\mathcal{W}_k$ and the swap gate that follows it act as the identity on the auxiliary leg, which simply moves with the emitter. Apart from the larger emitter tensor, the waveguide algorithm is therefore unchanged, and everything it can do carries over to the fused network; time-delayed feedback, where the extra swaps act only on photon bins, local Lindblad terms, and arbitrary quantum input pulses.

This construction has three further advantages. First, the two networks treat very different time scales, each with its own time step. The phonon memory of a few picoseconds is resolved with $\dttn=0.01\ps$ inside $\mathcal{P}_{1/2}$. The waveguide step is instead set by the pulses and the delay, with $\dtw=0.5\ps$ for the pulses of Fig.~\ref{fig:subtraction} and $\dtw=0.1\ps$ with the mirror, where $\tau$ must be a multiple of $\dtw$. The emission is followed over up to $1200\ps$, that is, over up to $1.2\times10^5$ phonon steps. Since the process tensor is uniform, the same tensor $f$ is used in every step. It is computed once for each bath and temperature, and then used for all pulses, photon numbers, delays and run lengths. The waveguide step need not be small compared to the phonon memory, and for these pulses, $\nu_c\dtw=0.5$. It only controls the splitting error and the time resolution of the stored field, which sets the bandwidth of the stored spectrum. A finer step leaves the pulse results unchanged (Appendix~\ref{app:convergence}), and to resolve the far wing of the SB in the emission spectrum, we use $\dtw=0.2\ps$ (Sec.~\ref{sec:spectrum}).

Second, the two memories are stored in different ways. The phonon memory is compressed into the bond $\daux\approx20$, while the memory of the mirror is stored as time bins, which the swaps bring to the emitter. A longer delay thus costs more swaps, but not a larger process tensor. In the previous exact treatment of phonons with time-delayed feedback~\cite{Kaestle2021}, the two memories were kept in two networks joined at the emitter, and the entanglement between them limited the memories to $4$ phonon steps and $4$ delay steps of $0.3\ps$, compared to $10^3$ phonon steps and up to $50$ delay steps here.

Third, since the process tensor depends on the emitter only through $\sigma^\dagger\sigma$, it conserves the excitation number, and so does the fused network. The SVDs therefore split into small independent blocks (Appendix~\ref{app:method}), which makes the method efficient. With the exact bath, a single photon takes seconds and a six-photon pulse about $20$\,min on a single core (Appendix~\ref{app:convergence}).

Since the output bins are stored rather than traced out, the final MPS is the full state of the scattered field, including its correlations with the emitter and the phonon memory, up to the truncation tolerance. Every property of the output field follows from contractions of this state after a single propagation. Examples are multi-time correlation functions, such as $G^{(1)}(t,t')=\expval{b^\dagger(t)b(t')}$ and $G^{(2)}(t_1,t_2)=\expval{b^\dagger(t_1)b^\dagger(t_2)b(t_2)b(t_1)}$, the photon-number distribution of any temporal mode, and the purity of the field. In particular, two-time correlation functions are obtained without the quantum regression theorem. This matters here for two reasons. The regression theorem assumes that the emitter and its environment remain in a product state, which is not the case for a non-Markovian phonon bath~\cite{Cosacchi2021PRL}, and for non-classical inputs such as Fock pulses, it requires a hierarchy of coupled master equations~\cite{Baragiola2012PRA}.

The main convergence parameters of the fused network are the bond cap $\chi$ and the bin cutoff $d_t$ of the waveguide MPS, and the three parameters of the process tensor. We discuss them, together with the cost of the simulations, in Appendix~\ref{app:convergence}.

\section{Exact emitted spectrum}
\label{sec:spectrum}
As a first test of the fused network, we compute a quantity that is known exactly, the spectrum of the light emitted by an initially excited emitter. It tests both parts of the phonon physics, namely the ZPL weight $\avB^2$ and the decay of the lattice correlations, which forms the SB.

\begin{figure}[t]
  \centering
  \includegraphics[width=\columnwidth]{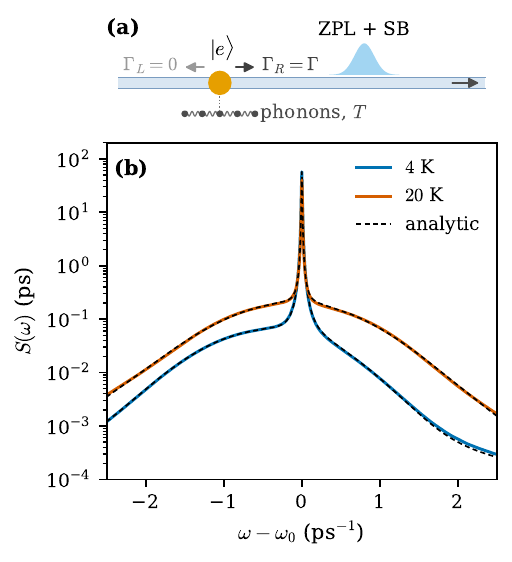}
  \caption{(a)~Configuration: a chirally coupled emitter ($\Gamma_R=\Gamma$, $\Gamma_L=0$) prepared in $\ket{e}$ and coupled to a phonon bath at temperature $T$ decays into the waveguide and emits a single photon, whose spectrum consists of the ZPL and the phonon SB. (b)~Emitted spectrum, normalized to unit area, computed with the fused network at $4$\,K and $20$\,K ($\dtw=0.2\ps$, solid) and compared to the analytic independent-boson spectrum, Eq.~\eqref{eq:spectrum} (black dashed), with no free parameter, versus the frequency $\omega-\omega_0$ measured from the ZPL. $\alpha=0.1\,\mathrm{ps}^2$, $\nu_c=1\pps$, $\Gamma=0.01\pps$.\label{fig:spectrum}}
\end{figure}

For an emitter prepared in $\ket{e}$ that decays into the waveguide, see Fig.~\ref{fig:spectrum}(a), the independent-boson model is exactly solvable, since the phonons couple only to the excited-state projector $\sigma^\dagger\sigma$. The emitted spectrum, normalized to unit area, is~\cite{Krummheuer2002,RoyChoudhury2015PRB,IlesSmith2017,Denning2020,BundgaardNielsen2021}
\begin{equation}
  S(\omega) = \frac{\avB^2}{\pi}\,\mathrm{Re}\int_0^\infty\! d\tau\,
  e^{-i(\omega-\omega_0)\tau-\Gamma\tau/2}\,e^{\phi(\tau)},
  \label{eq:spectrum}
\end{equation}
where $\omega-\omega_0$ is the frequency of the emitted light measured from the ZPL, and
the phase term is
\begin{equation}
  \phi(\tau)=\int_0^\infty\! d\nu\,\frac{J(\nu)}{\nu^2}\left[\coth\!\left(\frac{\nu}{2k_BT}\right)\cos\nu\tau-i\sin\nu\tau\right].
  \label{eq:phi}
\end{equation}
The product $G(\tau)\equiv\avB^2e^{\phi(\tau)}$ is the correlation function $\expval{B_+(\tau)B_-(0)}$ of the displacement operators $B_\pm$ of Sec.~\ref{sec:phonons}~\cite{Nazir2016,RoyChoudhury2015Optica}. It falls from $G(0)=1$ to $\avB^2$ within a few $1/\nu_c$, as the lattice relaxes after the emitter has changed its state.

Since $\phi(\tau)$ decays to zero within a few $1/\nu_c$, it is useful to write $e^{\phi}=1+(e^{\phi}-1)$, which splits the spectrum into two parts, $S=S_{\mathrm{ZPL}}+S_{\mathrm{SB}}$~\cite{IlesSmith2017,Denning2020}. The first part,
\begin{equation}
  S_{\mathrm{ZPL}}(\omega)=\frac{\avB^2}{\pi}\,\frac{\Gamma/2}{(\omega-\omega_0)^2+\Gamma^2/4},
  \label{eq:zpl}
\end{equation}
is a Lorentzian of weight $\avB^2$ and width $\Gamma$, the ZPL. The second part,
\begin{equation}
  S_{\mathrm{SB}}(\omega)\simeq\frac{\avB^2}{\pi}\,\mathrm{Re}\int_0^\infty\! d\tau\,
  e^{-i(\omega-\omega_0)\tau}\left[e^{\phi(\tau)}-1\right],
  \label{eq:sb}
\end{equation}
is the SB, with weight $1-\avB^2$ and a width of the order of $\nu_c$. Here, we have neglected the radiative decay $e^{-\Gamma\tau/2}$, since $e^{\phi}-1$ vanishes long before the emitter decays. The SB is asymmetric. At low temperature, the emitter can emit a phonon together with a red-shifted photon, but there are few thermal phonons to absorb, so the red side ($\omega<\omega_0$) of the SB is stronger than the blue side.

We now compute the same spectrum with the fused network. The emitter starts in $\ket{e}$ with the bath in thermal equilibrium, and we store the emitted field over $12$ lifetimes. From the stored field, we compute the first-order correlation function of the output field,
\begin{equation}
  G^{(1)}(t,t')=\expval{b^\dagger(t)b(t')},
  \label{eq:G1}
\end{equation}
which measures the coherence of the output field between the times $t$ and $t'$. The emission spectrum then follows as
\begin{equation}
  S(\omega)=\frac{1}{2\pi n_{\mathrm{tot}}}\int_0^{t_f}\! dt\!\int_0^{t_f}\! dt'\,G^{(1)}(t,t')\,e^{-i(\omega-\omega_0)(t-t')},
  \label{eq:SG1}
\end{equation}
where $t_f$ is the end of the simulation, and $n_{\mathrm{tot}}=\int_0^{t_f} dt\,G^{(1)}(t,t)$ is the total number of emitted photons, so that $S(\omega)$ has unit area like Eq.~\eqref{eq:spectrum}. The stored field is defined in the frame rotating at $\omega_L=\omega_0$, so the exponent contains $\omega-\omega_0$.

Figure~\ref{fig:spectrum}(b) compares the numerically obtained spectrum with the analytic expression at $4$ and $20$\,K. The numerical spectra reproduce the ZPL, the SB, and the asymmetry between the red and the blue side of the SB, which becomes weaker at higher temperature, where more phonons are available for absorption. Notably, the spectrum is obtained without the quantum regression theorem, since the stored output field contains all two-time correlations. In the next section, we start from the same initial state, but let the emitted light return to the emitter.

\section{Delayed feedback raises the indistinguishability}
\label{sec:feedback}
\begin{figure}[!t]
  \centering
  \includegraphics[width=\columnwidth]{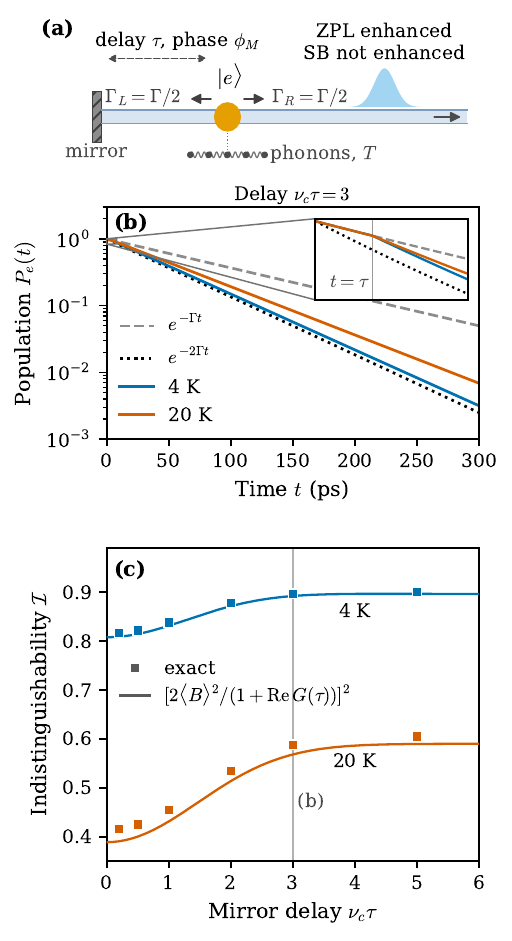}
  \caption{Emitter in front of a mirror. (a)~Setup: an emitter prepared in $\ket{e}$ and coupled to a phonon bath decays with the rates $\Gamma_R=\Gamma_L=\Gamma/2$ into the two directions of a waveguide that is terminated by a mirror. The light emitted toward the mirror returns after the round-trip time $\tau$ with the phase $\phi_M=0$. For delays beyond the phonon memory, the mirror enhances the ZPL but not the SB. (b)~Excited-state population for $\nu_c\tau=3$ at $4$\,K and $20$\,K, compared with $e^{-\Gamma t}$ (no mirror) and $e^{-2\Gamma t}$ (mirror without phonons for $\Gamma\tau\ll1$). The inset shows the first $8\ps$ on linear axes, where the decay follows $e^{-\Gamma t}$ until the reflected light returns at $t=\tau$. (c)~Indistinguishability of the emitted photon, Eq.~\eqref{eq:I}, versus the delay with the exact bath (squares) and Eq.~\eqref{eq:Itau} (lines). The vertical line marks the delay of panel (b). Parameters are $\Gamma=0.01\pps$, $\dtw=0.1\ps$, and $400\ps$ of emission. Phonon parameters as in Sec.~\ref{sec:method} and Fig.~\ref{fig:spectrum}.\label{fig:feedback}}
\end{figure}

We now terminate the waveguide with a mirror, see Fig.~\ref{fig:feedback}(a). The emitter starts in $\ket{e}$ as in Sec.~\ref{sec:spectrum}, but the light that it emits toward the mirror returns after the round-trip time $\tau$ and interferes with the light that it emits at that time, Eq.~\eqref{eq:Hkfb}. We choose the round-trip phase $\phi_M=0$ at the ZPL frequency, so that the interference is constructive. Without phonons and for $\Gamma\tau\ll1$, the emitter then decays with the bare rate $\Gamma$ until $t=\tau$, and with the doubled rate $2\Gamma$ afterwards~\cite{Pichler2016,Regidor2021}. With phonons and a finite delay, however, both environments are non-Markovian---the waveguide through the delay $\tau$ and the phonons through their memory of a few $1/\nu_c$. The interesting regime is where the two memories are comparable, and here we treat both exactly.

As a useful figure of merit, we use the indistinguishability of the emitted photons,
\begin{equation}
  \mathcal{I}=\frac{\int\!dt\int\!dt'\,|G^{(1)}(t,t')|^2}{\left[\int\!dt\,G^{(1)}(t,t)\right]^2}=\Tr\rho_1^2,
  \label{eq:I}
\end{equation}
with $G^{(1)}$ of the output field, Eq.~\eqref{eq:G1}. This is the visibility of the Hong--Ou--Mandel dip when two photons from two identical and independent emitters interfere on a beam splitter~\cite{Kiraz2004PRA,IlesSmith2017}. It equals the purity $\Tr\rho_1^2$ of the normalized one-photon density matrix $\rho_1$ of the output field~\cite{Mosley2008PRL} (see Appendix~\ref{app:method} for a derivation), so $\mathcal{I}=1$ only for a photon in a single pure wave packet. Since the emitter starts in $\ket{e}$ and the phonons conserve the excitation number, the output field holds exactly one photon at the end of the simulation, apart from a vacuum part with a probability below $2\times10^{-3}$, since the photon may not yet have been emitted. Up to this vacuum part, the indistinguishability is therefore the purity of the stored output field, which is simply the squared norm of its vectorized MPS (Appendix~\ref{app:method}). Without the mirror and for $\Gamma\ll\nu_c$, only the ZPL photons are coherent, and the indistinguishability is approximately the square of the ZPL weight, $\mathcal{I}\approx\avB^4$~\cite{IlesSmith2017}.
This holds for the instantaneous excitation used here, and approximately also for a resonant $\pi$ pulse that is short compared with the lifetime, as in the feedback scheme of Ref.~\cite{Crowder2024PRA}, although EID during the pulse can lower $\mathcal{I}$ further~\cite{Gustin2018PRB}.

Figure~\ref{fig:feedback}(b) shows the excited-state population for $\nu_c\tau=3$. Until the reflected light returns, the emitter decays with the bare rate $\Gamma$ (inset). Afterwards, it decays faster, but more slowly than the phonon-free rate $2\Gamma$, and more slowly at $20$\,K than at $4$\,K.

To understand this, we split the emission into the ZPL and the SB. Without the mirror, the emitter decays with the rate $\avB^2\Gamma$ into the ZPL and with the rate $(1-\avB^2)\Gamma$ into the SB. The mirror changes the rate at which light of frequency $\omega$ is emitted from $\Gamma$ to $\Gamma[1+\cos((\omega-\omega_0)\tau)]$~\cite{Dorner2002,Hoi2015NatPhys}, since the reflected light returns with the round-trip phase $(\omega-\omega_0)\tau$ relative to the light emitted at that time. For $\Gamma\tau\ll1$, we obtain the total decay rate by averaging this rate over the emission spectrum, Eq.~\eqref{eq:spectrum}. Since the spectrum is the Fourier transform of $G(\tau)$, this gives
\begin{equation}
  \Gamma_M(\tau)=\Gamma\left[1+{\rm Re}\,G(\tau)\right].
  \label{eq:GammaM}
\end{equation}
The ZPL has the width $\Gamma\ll1/\tau$ and sits on a maximum of the interference pattern, so its rate is doubled to $2\avB^2\Gamma$ for all delays. The fraction of the emission in the ZPL is thus $2\avB^2\Gamma/\Gamma_M(\tau)$, and as without the mirror, the indistinguishability is approximately the square of this fraction,
\begin{equation}
  \mathcal{I}(\tau)\approx\left(\frac{2\avB^2}{1+{\rm Re}\,G(\tau)}\right)^2.
  \label{eq:Itau}
\end{equation}
The mirror thus samples the phonon correlation function at the delay $\tau$. This is the mirror counterpart of the decay of a QD in a structured photonic reservoir, where the emitter samples the local density of states over the whole SB rather than only at the ZPL frequency, so that Fermi's golden rule breaks down~\cite{RoyChoudhury2015PRB,RoyChoudhury2015Optica}.

Equation~\eqref{eq:Itau} contains two limits. For short delays, $\nu_c\tau\ll1$, the lattice cannot relax during the round trip, and $G(\tau)\approx G(0)=1$. The round-trip phase then hardly varies across the SB, and the mirror enhances the ZPL and the SB alike. The emitter simply decays twice as fast, and $\mathcal{I}\approx\avB^4$ as without the mirror, since such a broadband rate increase gives no gain~\cite{IlesSmith2017}. For long delays, $\nu_c\tau\gg1$, the lattice has relaxed, and $G(\tau)\approx\avB^2$. The SB, which has a width of the order of $\nu_c$, then covers many periods of the interference pattern, so that constructive and destructive interference cancel, and its rate stays the same. The total decay rate is then $\Gamma_M=2\avB^2\Gamma+(1-\avB^2)\Gamma=(1+\avB^2)\Gamma$, which is why the emitter in Fig.~\ref{fig:feedback}(b) decays more slowly at $20$\,K, where $\avB^2$ is smaller. Since only the ZPL is enhanced, its fraction of the emission rises from $\avB^2$ to $2\avB^2/(1+\avB^2)$, and the indistinguishability becomes
\begin{equation}
  \mathcal{I}\approx\left(\frac{2\avB^2}{1+\avB^2}\right)^2,
  \label{eq:Ilong}
\end{equation}
that is, $0.90$ at $4$\,K and $0.59$ at $20$\,K. This is the frequency-selective Purcell enhancement of a cavity that is narrower than the SB~\cite{IlesSmith2017,Grange2017PRL}, here with a Purcell factor of two, but without a high-quality cavity and with all photons in the waveguide.

Figure~\ref{fig:feedback}(c) compares Eq.~\eqref{eq:Itau} (lines) with the exact results (squares). For short delays, $\mathcal{I}$ stays close to its value without the mirror. As $\tau$ grows beyond the phonon memory, $\mathcal{I}$ rises and saturates for $\nu_c\tau\gtrsim3$ at the long-delay limit, from $0.81$ without the mirror to $0.90$ at $4$\,K and from $0.41$ to $0.60$ at $20$\,K. The gain is thus largest where the phonons are most harmful, and it comes without spectral filtering and without loss. Equation~\eqref{eq:Itau} approximately follows the exact results at all delays.

In experiments, the SB is usually removed with a spectral filter, at the cost of the fraction $1-\avB^2$ of the photons~\cite{IlesSmith2017,Dusanowski2022NL}. The mirror reduces this cost, since the fraction of the photons in the ZPL, and thus the efficiency after filtering, rises from $\avB^2$ to $2\avB^2/(1+\avB^2)$, that is, from $0.90$ to $0.95$ at $4$\,K and from $0.63$ to $0.77$ at $20$\,K. In Ref.~\cite{Crowder2024PRA}, the phonons were described by a Markovian dephasing of the ZPL, and the feedback improved $\mathcal{I}$ because the emitter decayed faster. A faster decay alone does not reduce the SB, as seen for $\nu_c\tau\ll1$, so the gain found here comes from the interference instead. In Ref.~\cite{Crowder2024PRA}, the delay is chosen so that the reflected light returns after the excitation pulse, which makes it far longer than the phonon memory. At such a delay, the mirror thus both limits the dephasing of the ZPL, through the faster decay, and reduces the SB, through the interference.

For $\nu_c$ in the range of $1.3$--$2.2\pps$ fitted for InGaAs QDs (Sec.~\ref{sec:method}), $\nu_c\tau=3$ corresponds to $\tau\approx1.4$--$2.3\ps$, that is, to an emitter--mirror distance $L=c\tau/(2n_g)$ of about $50\,\mu$m in a nanobeam waveguide with group index $n_g\approx5$, or a few $\mu$m in a slow-light photonic-crystal waveguide, provided that the round-trip phase is stabilized. These numbers assume a perfect mirror and a coupling efficiency $\beta=1$, and any loss of the reflected light reduces the gain.

\section{Photon subtraction}
\label{sec:subtraction}

\begin{figure*}[t]
  \centering
  \includegraphics[width=\textwidth]{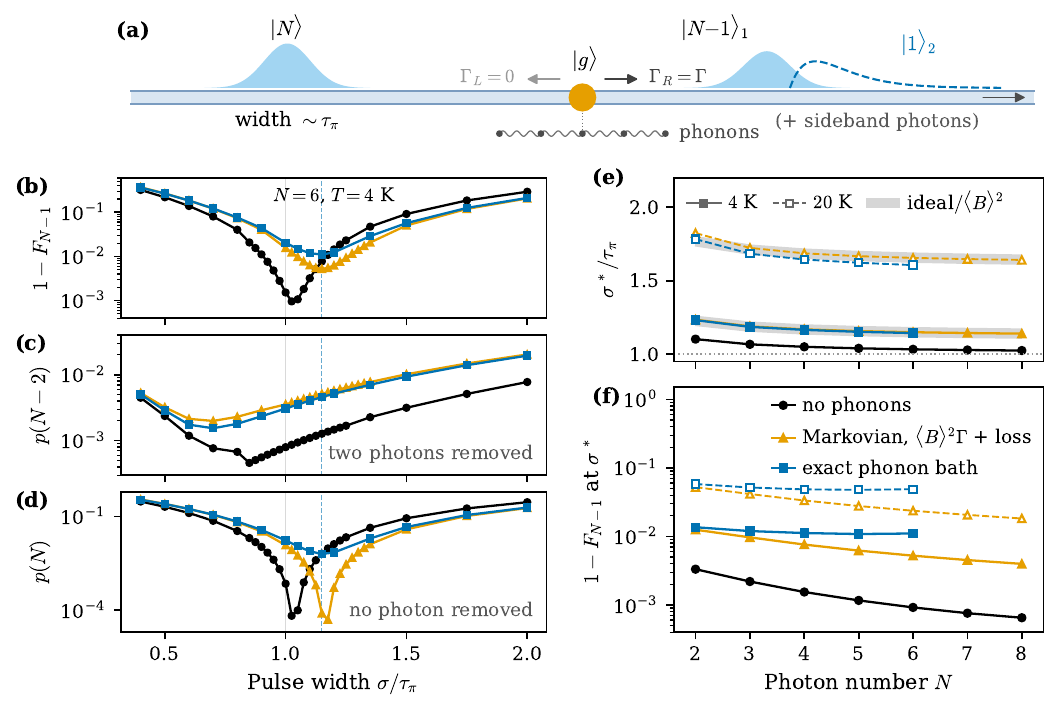}
  \caption{
  Photon subtraction with and without phonons. (a)~Sketch of the protocol: an $N$-photon Fock pulse of width $\sim\tau_\pi$, Eq.~\eqref{eq:taupi}, scatters off a chirally coupled emitter ($\Gamma_R=\Gamma$, $\Gamma_L=0$) with a phonon bath. Ideally, $N-1$ photons pass in mode $1$ and the emitter places one photon in the delayed mode $2$; with phonons, part of the light is emitted into the SB. (b)~Fock fidelity error $1-F_{N-1}$ of the passed photons, Eq.~\eqref{eq:F}, and probabilities that (c)~two photons or (d)~no photon are removed from the input-pulse mode, for $N=6$ at $4$\,K versus the pulse width $\sigma$, without phonons (black circles), for the Markovian ZPL-loss model with coupling $\avB^2\Gamma$ and loss rate $(1-\avB^2)\Gamma$ (orange triangles), and with the exact bath (blue squares). The dashed line marks the predicted optimum of the exact bath, the ideal one divided by $\avB^2$, and the thin gray line marks $\sigma=\tau_\pi$. The grid spacing is $0.1\,\tau_\pi$ in the tails and $0.025$--$0.05\,\tau_\pi$ around the optima. (e)~Optimal width $\sigma^*$ of each model versus photon number, at $4$\,K (filled markers, solid lines) and at $20$\,K (open markers, dashed lines). The gray bands show the ideal $\sigma^*$ divided by $\avB^2=0.90$ ($4$\,K) and $\avB^2=0.63$ ($20$\,K). The dotted line marks $\sigma^*=\tau_\pi$. Without phonons, the result does not depend on temperature. (f)~Fock fidelity error $1-F_{N-1}$ at the optimal width, with the markers and lines of (e). $\dtw=0.5\ps$ ($0.46\ps$ for $\sigma=0.4\,\tau_\pi$); bin cutoffs as in Appendix~\ref{app:convergence}; other parameters as in Sec.~\ref{sec:method}.\label{fig:subtraction}}
\end{figure*}

We now turn to quantum pulses. A TLE can hold only one excitation at a time, which makes its response to a resonant pulse nonlinear in the photon number.
Lund \textit{et al.}~\cite{Lund2024} showed that this nonlinearity can be used to remove exactly one photon from an $N$-photon pulse, see Fig.~\ref{fig:subtraction}(a). Related schemes were proposed in Refs.~\cite{Pinotsi2008PRL,Honer2011PRL}, and single-photon extraction from a pulse has been demonstrated with a single atom~\cite{Rosenblum2016NatPhoton}. If the pulse is short compared to the lifetime, the emitter absorbs one photon during the pulse and emits it mostly after the pulse has passed, so the outgoing field contains $N-1$ photons in a mode close to the input pulse and one photon in a delayed mode.
For a Gaussian Fock pulse, $\xi(t)=(\pi\sigma^2)^{-1/4}e^{-(t-t_0)^2/(2\sigma^2)}$, this works best when the pulse acts on the emitter as a $\pi$ pulse, which happens for the width $\sigma=\tau_\pi$ with~\cite{Lund2024}
\begin{equation}
  \tau_\pi=\frac{\pi^{3/2}}{8\Gamma N}.
  \label{eq:taupi}
\end{equation}

This is the temporal pulse width for which a classical pulse with the same mean photon number would invert the emitter, and it decreases as $1/N$, since the coupling of the pulse to the emitter grows with the photon number. This classical estimate is only approximate, since a traveling quantum pulse does not interact with the emitter like a single mode in the Jaynes--Cummings model~\cite{Christiansen2024JOSAB}, and below, we determine the optimal width of each model numerically. Photon subtraction is a strongly nonlinear operation, and if the subtracted photon is separated from the passed ones, the protocol becomes a resource for photon sorting~\cite{Ralph2015,Yang2022PRL,Nielsen2026} and for the preparation of non-classical states such as optical cat states~\cite{Ourjoumtsev2006}. So far, the protocol has only been modeled with Markovian emitter imperfections, namely an imperfect coupling to the waveguide, described by an additional decay rate~\cite{Lund2024}. As we show below, the phonons act much like such an imperfect coupling, but not completely.

As in Ref.~\cite{Lund2024}, we quantify the success of the protocol by the probability $p(N-1)$ to find exactly $N-1$ photons in the temporal mode $\xi(t)$ of the input pulse. This mode is annihilated by $A_\xi=\int dt\,\xi^*(t)\,b(t)$, and its photon-number distribution follows from the normally ordered moments of $A_\xi$~\cite{KelleyKleiner1964,Cahill1969a,MandelWolf1995},
\begin{equation}
  p(n)=\sum_{k\ge n}\frac{(-1)^{k-n}}{n!\,(k-n)!}\expval{A_\xi^{\dagger k}A_\xi^k},
  \label{eq:F}
\end{equation}
where each moment $\expval{A_\xi^{\dagger k}A_\xi^k}$ is the $k$-photon correlation function of the output field, $\expval{b^\dagger(t_1)\cdots b^\dagger(t_k)\,b(t_k')\cdots b(t_1')}$, integrated against $\xi(t_1)\cdots\xi(t_k)\,\xi^*(t_1')\cdots\xi^*(t_k')$. Like all correlation functions of the output field, these are available from the stored state after a single propagation (Sec.~\ref{sec:observables} and Appendix~\ref{app:method}). In the cascaded master equation used in Ref.~\cite{Lund2024}, the same $p(n)$ is the photon-number distribution of a virtual output cavity that picks up the mode $\xi(t)$~\cite{Kiilerich2019}. We call $F_{N-1}=p(N-1)$ the Fock fidelity of the passed photons, and $1-F_{N-1}$ the Fock fidelity error. It counts the passed photons, whatever the other temporal modes contain, and since it is the population of a single pure state of the pulse mode, any mixedness of that mode lowers it. The two most likely errors are that the emitter removes two photons, with probability $p(N-2)$, or none, with probability $p(N)$.

We compare three models: (i) the ideal emitter without phonons, (ii) the exact phonon bath, and (iii) a Markovian model in which the emitter couples coherently to the waveguide with the reduced rate $\avB^2\Gamma$, which is the ZPL part of its emission, and decays with the rate $(1-\avB^2)\Gamma$ into an additional loss channel, which takes the place of the SB. We call it the ZPL-loss model. Its total decay rate is $\Gamma$, as for the exact bath, and it is equivalent to the imperfect waveguide coupling of Ref.~\cite{Lund2024} with the coupling efficiency $\beta=\avB^2$. In the density-matrix MPS, the loss channel is a local Lindblad term with the collapse operator $c=\sqrt{(1-\avB^2)\Gamma}\,\sigma$~\cite{Bundgaard-Nielsen2026DecoherenceStates}.
Each model is compared at its own optimal width $\sigma^*$, the width that maximizes $F_{N-1}$ (Appendix~\ref{app:method}). Unless stated otherwise, all results in this section are at $4$\,K.

Figures~\ref{fig:subtraction}(b--d) show the Fock fidelity error and the two main error probabilities for $N=6$ versus the pulse width. Without phonons, the protocol works best close to $\sigma=\tau_\pi$, where $1-F_{N-1}\approx10^{-3}$. For shorter or longer pulses, the pulse no longer acts as a $\pi$ pulse, the emitter often removes no photon, and $p(N)$ grows. With phonons, the optimum moves to longer pulses, and the fidelity error at the optimum is about ten times larger.

Figure~\ref{fig:subtraction}(e) shows that the optimal width with phonons follows the ideal one divided by $\avB^2$ (gray bands) for all $N$ that we simulated with the exact bath, $N\le6$. The reason is that only the ZPL part of the emitter response is coherent with the pulse~\cite{Krummheuer2002,RoyChoudhury2015PRB,McCutcheon2013PRL}, so the coherent coupling to the waveguide is reduced from $\Gamma$ to $\avB^2\Gamma$~\cite{IlesSmith2017PRB,Brash2019PRL,Koong2019PRL}. This is the same polaron renormalization that reduces the Rabi frequency of a classical drive from $\Omega$ to $\avB\Omega$~\cite{Forstner2003PRL,Vagov2007PRL,McCutcheon2010NJP,Roy2011PRX,Nazir2016}, which has been observed in Rabi rotations of QDs~\cite{Ramsay2010PRLb} and must be taken into account when drive strengths are calibrated in waveguide experiments~\cite{Dusanowski2022NL}.
For a Fock pulse, the classical-equivalent pulse area of a Gaussian pulse is $\theta\propto\sqrt{\Gamma N\sigma}$, which gives Eq.~\eqref{eq:taupi} for $\theta=\pi$. With the renormalization, $\theta\propto\avB\sqrt{\Gamma N\sigma}$, and $\theta=\pi$ requires $\sigma^*\propto1/(\avB^2\Gamma N)$. The optimal width is thus about $11\%$ longer than without phonons at $4$\,K, and about $60\%$ longer at $20$\,K. The ZPL-loss model, whose coherent coupling is $\avB^2\Gamma$ by construction, gives the same optimal width.

In Fig.~\ref{fig:subtraction}(f), we show the Fock fidelity error at the optimal width versus $N$. Without phonons, it falls with $N$, as also found in Ref.~\cite{Lund2024}. With the exact bath, it is about $0.01$ at $4$\,K and $0.05$ at $20$\,K, and nearly independent of $N$. Here, the ZPL-loss model fails. It agrees with the exact bath for $N=2$, but its fidelity error falls with $N$, and for $N=6$ it is half the exact value. Figures~\ref{fig:subtraction}(c,d) show where this difference comes from. In the ZPL-loss model, the error at the optimum is almost entirely $p(N-2)$. The emitter can decay into the loss channel while the pulse is still present and then absorb a second photon. The probability for this is of the order of the loss rate times the pulse duration, $(1-\avB^2)\Gamma\sigma^*\propto1/N$, so this error falls with $N$. With the exact bath, $p(N-2)$ is nearly the same, since the SB takes the role of the loss channel. In addition, however, the exact bath has a floor in $p(N)$, the probability that no photon is removed, which the Markovian model does not have. This is the expected EID~\cite{Forstner2003PRL,Ramsay2010PRLa,Roy2011PRL}.

During the pulse, the emitter is driven with a Rabi frequency $\Omega$ of the order of $1/\sigma^*$. The driven emitter has two dressed states, split by $\Omega$, and the bath can emit or absorb a phonon of energy $\Omega$ while the emitter jumps between them. Such a jump interrupts the Rabi rotation, so the pulse no longer inverts the emitter, and with some probability, no photon is absorbed. The rate of these jumps is set by the phonon spectral density at the Rabi frequency, $J(\Omega)\coth(\Omega/2k_BT)$, which grows with $\Omega$ for $\Omega<\nu_c$~\cite{Ramsay2010PRLa,Nazir2016}. Since $\sigma^*\propto1/N$, the Rabi frequency grows as $\Omega\propto N$, and so does $p(N)$. The two errors are of similar size, and since one falls and the other grows with $N$, the fidelity error stays nearly constant.

\subsection{Dynamical decoupling from phonons}
\begin{figure}[t]
  \centering
  \includegraphics[width=\columnwidth]{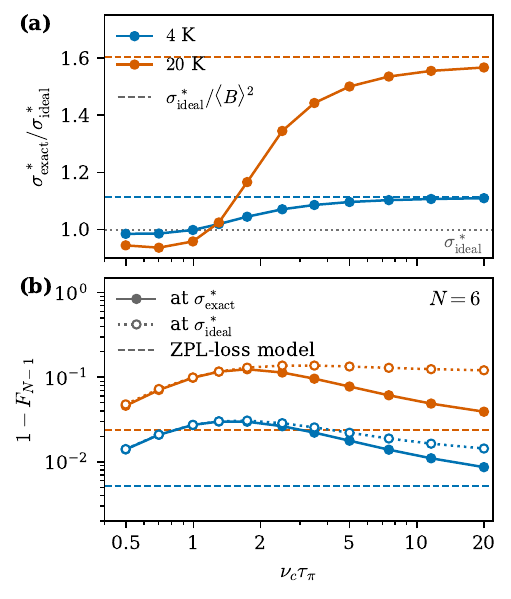}
  \caption{Limits of the $1/\avB^2$ rule for $N=6$. (a)~Optimal pulse width of the exact bath relative to the ideal emitter, $\sigma^*_{\mathrm{exact}}/\sigma^*_{\mathrm{ideal}}$, versus $\nu_c\tau_\pi$ at $4$\,K (blue) and $20$\,K (orange). Here, $\tau_\pi$ is changed by varying $\Gamma$ from $0.006$ to $0.23\pps$, with the phonon bath fixed; the points at $\nu_c\tau_\pi=11.6$ are the $\Gamma=0.01\pps$ results of Fig.~\ref{fig:subtraction}. Dashed lines: the ideal width divided by $\avB^2$, which the ZPL-loss model (coupling $\avB^2\Gamma$ and loss rate $(1-\avB^2)\Gamma$) reproduces to within $1\%$ for every $\nu_c\tau_\pi$; dotted line: the ideal width (no renormalization). (b)~Fock fidelity error $1-F_{N-1}$ at the optimal width of the exact bath (filled markers, solid lines) and at the width of the bare emitter, $\sigma^*_{\mathrm{ideal}}$ (open markers, dotted lines), with the ZPL-loss model at its optimum as dashed lines. $\dtw=0.05\,\sigma$, at most $0.25\ps$ ($0.5\ps$ for $\Gamma\le0.01\pps$), and $d_t=4$; other parameters as in Sec.~\ref{sec:method}.\label{fig:rule}}
\end{figure}

The renormalization of the coupling assumes that the phonons can follow the pulse, that is, that the pulse is long compared to the phonon memory, $\nu_c\tau_\pi\gg1$. In Fig.~\ref{fig:subtraction}, $\nu_c\tau_\pi$ was between $12$ and $35$. To find where this rule breaks down, we vary $\Gamma$, which changes $\tau_\pi\propto1/\Gamma$, while the bath correlation time stays the same.
Figure~\ref{fig:rule} shows the result for $N=6$, where $\Gamma$ is varied from $0.006\pps$ to $0.23\pps$. For $\nu_c\tau_\pi\gtrsim10$, the optimal width is the ideal one divided by $\avB^2$, as in Fig.~\ref{fig:subtraction}.

For shorter pulses, the shift of the optimal width shrinks, and for $\nu_c\tau_\pi\lesssim1$, it has disappeared, so that the optimal width is that of the bare emitter. The pulse is then faster than the phonon memory, the lattice cannot relax during the pulse, and the emitter responds with its bare coupling $\Gamma$. Still, as shown in Fig.~\ref{fig:rule}(b), the error due to phonons does not disappear, and it stays far above the error of about $10^{-3}$ without phonons. The error rises as the pulse gets shorter, peaks near $\nu_c\tau_\pi\approx2$, where the Rabi frequency of the pulse approaches the frequencies at which $J(\nu)$ is largest, and falls again for even shorter pulses. Figure~\ref{fig:rule}(b) also shows the cost of ignoring the renormalization, that is, of using the width of the bare emitter. For long pulses, this raises the error by about half at $4$\,K and more than doubles it at $20$\,K, whereas for $\nu_c\tau_\pi\lesssim1$, where the bare width is nearly optimal anyway, it costs almost nothing.

For a given emitter, $\tau_\pi\propto1/(\Gamma N)$, and $\nu_c\tau_\pi\approx2$, where the phonon error is largest, corresponds to $N\approx0.35\,\nu_c/\Gamma$. For our parameters, this is about $35$ photons. However, strongly Purcell-enhanced emitters reach this regime with far fewer photons. For the radiative lifetime of $1/\Gamma=22.7\ps$ reported for a QD in a waveguide-coupled photonic-crystal cavity~\cite{Liu2018NatNano}, it is reached at $N\approx8$.

\section{Conclusion and outlook}
\label{sec:conclusion}

In this paper, we have presented a tensor-network method that treats the quantized field of a waveguide, including time-delayed feedback, and the non-Markovian coupling of an emitter to a phonon bath, both exactly. The vectorized density-matrix time-bin MPS of the waveguide and the uniTEMPO process tensor of the phonon bath are fused at the emitter site, where the bath adds an auxiliary bond whose dimension grows with the coupling strength and memory time of the phonon bath. The method reproduces the analytic independent-boson emission spectrum without the quantum regression theorem. Since the excitation number is conserved, the SVDs of the network are block diagonal, and the method is efficient enough that systematic scans over pulse widths, photon numbers and delays with an exact phonon bath can be run.

With both environments non-Markovian, we have shown that a mirror, which introduces a time-delayed feedback, raises the indistinguishability of the photons emitted by a QD, from $0.81$ to $0.90$ at $4$\,K and from $0.41$ to $0.60$ at $20$\,K, without filtering and without loss. The dependence on the delay approximately follows a simple closed form, in which the mirror samples the phonon correlation function at the round-trip time. Once the round-trip time exceeds the phonon memory, only the ZPL is still coherent with its own reflection, so the mirror enhances the ZPL but not the SB, which makes it a frequency-selective Purcell enhancement with a Purcell factor of two. For delays shorter than the phonon memory, the mirror enhances the ZPL and the SB alike, and there is no gain. With a spectral filter, the mirror instead raises the efficiency of the source, from $0.90$ to $0.95$ at $4$\,K. In the feedback scheme of Ref.~\cite{Crowder2024PRA}, where the delay is far longer than the phonon memory, the mirror therefore reduces the SB in addition to the Markovian dephasing of the ZPL considered there.

Finally, we have simulated deterministic photon subtraction from Fock pulses with up to six photons. For pulses longer than the phonon memory, the exact bath acts like a Markovian emitter whose coherent coupling to the pulse is reduced from $\Gamma$ to $\avB^2\Gamma$, while the SB acts as a loss channel that can be filtered. This is the quantum-pulse counterpart of the polaron renormalization of the Rabi frequency, and it gives a simple design rule: the pulse should not be designed from the measured radiative rate $\Gamma$ alone, but from the coherent coupling $\avB^2\Gamma$, which can be obtained from the ZPL fraction of the measured emission spectrum. The correction grows with temperature, from about $11\%$ at $4$\,K to $60\%$ at $20$\,K. With this correction and at $4$\,K, the passed $N-1$ photons are left in a high-fidelity Fock state for all $N$ up to six, with a Fock fidelity error of about $0.01$. This error does not fall with $N$, as a loss model would predict, since EID adds an error that grows with the drive strength. For pulses as short as the phonon memory, the renormalization disappears, and the optimal width approaches that of the bare emitter.

We note that the independent-boson model has a lifetime-limited ZPL. Mechanisms that broaden the ZPL itself, such as quadratic phonon coupling or spectral diffusion, can be included as local Lindblad terms in the same method, and the spectral density of partly confined phonons in nanobeam and photonic-crystal waveguides~\cite{Tighineanu2018PRL,FerreiraNeto2024PRB,Dreessen2019QST} enters only through $J(\nu)$.

Several extensions are within reach. Spin-based cluster-state generation~\cite{Tiurev2021,Koecher2026} requires a multilevel emitter and classical control pulses. The mirror and the Fock pulses can be combined directly, for example for photon subtraction in front of a mirror, where the mirror should enhance the coherent ZPL coupling but not the SB loss. Several emitters with independent baths can be treated by giving each emitter its own auxiliary bond. Since the full output state is stored, multi-time correlations of the scattered field, such as two-photon coincidence maps, are also directly accessible. Pure dephasing breaks the factorization of two-photon correlators at first order, whereas loss does not~\cite{Kozma2026arXiv}. Since the filtered sideband acts like loss, the exact bath should largely preserve this factorization, and any deviation would directly measure the non-Markovian part of the phonon coupling. The stored output state also gives access to heralded protocols, such as the preparation of optical cat states by photon subtraction from squeezed light~\cite{Ourjoumtsev2006,Lund2024}. Finally, the same approach gives dynamic resonance fluorescence~\cite{Liu2024NatPhoton} driven by quantum pulses~\cite{ArranzRegidor2025PRR}, and realistic models of the emitter as a nonlinear node in quantum photonic neural networks~\cite{Steinbrecher2019npjQI,BorasVazquez2026arXiv,Ewaniuk2025Roadmap,Basani2025npjQI}.

\begin{acknowledgments}
This work was supported by the Danish National Research Foundation through NanoPhoton - Center for Nanophotonics, Grant No. DNRF147; the Natural Sciences and Engineering Research Council of
Canada (NSERC); the Canadian Foundation for Innovation (CFI); and Queen's
University, Canada.
\end{acknowledgments}

\section*{Data Availability}
The data that support the findings of this article are openly available~\cite{PhononCode2026}, together with a self-contained version of the code. The simulations are based on the open-source packages QwaveMPS~\cite{Regidor2026} and uniTEMPO~\cite{Link2024}.

\section*{AI Use Disclosure}
We used Claude (Anthropic, model Claude Opus 5.5, through Claude Code) in this work. The authors conceived the project, wrote the original simulation code (fusing of the two tensor networks), and chose the physical systems and the results presented. Under our direction, Claude was used to debug, extend, and optimize the code, including the block-sparse SVD, to write scripts for the simulations and figures, and to run and analyze simulations. Claude drafted and reviewed parts of the text based on our instructions and comments, and the authors reviewed and edited all text carefully. We verified the numerical results through comparison with analytic results and comparison between the original and the optimized code. The authors take full responsibility for the content of this paper.

\appendix
\section{Method details}
\label{app:method}
\textit{Liouvillian and splitting.} The waveguide step $\mathcal{W}_k=\exp(\mathcal{L}_k\dtw)$ uses the Liouvillian $\mathcal{L}_k$ of Eq.~\eqref{eq:Wk}, acting on the vectorized emitter--bin pair (with the mirror, Eq.~\eqref{eq:Hkfb}, on the emitter and two bins). Since $\omega_L=\omega_0$, the emitter term in Eqs.~\eqref{eq:H}, \eqref{eq:Wk} and \eqref{eq:Hkfb} is $R\,\sigma^\dagger\sigma$. The process tensor adds the polaron shift $-R$, so that the emitter responds at the ZPL frequency, and with the mirror, $\phi_M$ is the round-trip phase at this frequency. Without phonons and in the Markovian models, $R=0$. The half steps $\mathcal{P}_{1/2}$ contract the enlarged emitter tensor with $m/2$ consecutive copies of the uniTEMPO tensor $f$, where $m=\dtw/\dttn$. The number $m$ is even in all runs with phonons, except for the longest pulses with $\dtw=0.25\ps$ in Fig.~\ref{fig:rule} ($m=25$), where the two half steps contain $13$ and $12$ tensors.

\textit{Swap and SVD.} After $\mathcal{W}_k$, the emitter, together with its auxiliary leg, is swapped past bin $k$ with the identity-extended swap gate. The two-site tensor of bin $k$ and the emitter is then split by a single SVD, which sets the bond between them. Since $\mathcal{P}_{1/2}$ acts only on the emitter tensor, it makes no difference whether the second $\mathcal{P}_{1/2}$ is applied before or after this SVD. With the mirror, every swap that moves the returning bin is also followed by an SVD.

\begin{figure}[t]
  \centering
  \includegraphics[width=\columnwidth]{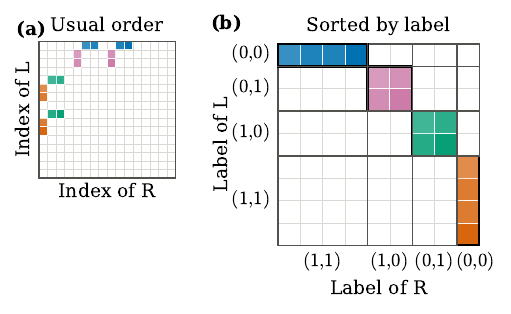}
  \caption{Block structure of the SVD for the density matrix of Eq.~\eqref{eq:rho_example}, with $(a_1,a_2,b_1,b_2)\propto(0.55,0.40,0.58,0.45)$. (a)~Nonzero entries of $\Theta$ in the usual order of the vectorized indices of L (rows) and R (columns), colored by the label $(n,n')$ of the row. Darker colors mark larger magnitudes. (b)~$\Theta$ sorted by the labels of L and R, without the rows and columns that are zero everywhere (those involving $\ket{11}$).\label{fig:blocks}}
\end{figure}

\textit{Block-sparse SVD.} The SVD that splits bin $k$ from the emitter dominates the cost of a time step. Since the number of excitations is conserved, it can be done block by block without any approximation, which is the standard way to exploit a U(1) symmetry in tensor networks~\cite{Singh2011PRB}. As an example, we consider one photon shared by two parts L and R, each with the states $\ket{00}$, $\ket{01}$, $\ket{10}$ and $\ket{11}$, in the state $\ket{\Psi}=\ket{\phi}_L\ket{00}_R+\ket{00}_L\ket{\chi}_R$ with $\ket{\phi}=a_1\ket{10}+a_2\ket{01}$ and $\ket{\chi}=b_1\ket{10}+b_2\ket{01}$. Its density matrix is
\begin{align}
  \rho={}&(\ket{\phi}\bra{\phi})_L(\ket{00}\bra{00})_R+(\ket{00}\bra{00})_L(\ket{\chi}\bra{\chi})_R\nonumber\\
  &+(\ket{\phi}\bra{00})_L(\ket{00}\bra{\chi})_R+(\ket{00}\bra{\phi})_L(\ket{\chi}\bra{00})_R.
  \label{eq:rho_example}
\end{align}
After vectorization, each index of L or R labels an operator $\ket{\mu}\bra{\nu}$ and thus carries the pair $(n,n')$ of excitation numbers of $\ket{\mu}$ and $\ket{\nu}$. The SVD decomposes the matrix $\Theta$ that holds the entries of $\rho$ with one row for each index of L and one column for each index of R, see Fig.~\ref{fig:blocks}(a). Since the ket and the bra each contain one photon, the labels of L and R add up to $(1,1)$ in every term of Eq.~\eqref{eq:rho_example}. If we sort the rows and the columns by their labels, $\Theta$ thus becomes block diagonal, see Fig.~\ref{fig:blocks}(b), and its SVD reduces to the SVDs of the much smaller blocks.

In the simulation, the number of excitations is conserved by $\mathcal{W}_k$, by the swaps and by $\mathcal{P}_{1/2}$, since the process tensor depends on the emitter only through $\sigma^\dagger\sigma$. L is the output field up to and including bin $k$, and R is the emitter together with the remaining input. Since every bond index carries the excitation numbers of all sites on its side, the labels of L and R add up to $(N,N)$, where $N$ is the number of photons in the pulse, or $N=1$ for the excited emitter in front of the mirror. This gives up to $(N+1)^2$ blocks. We truncate the pooled singular values of all blocks with the same criterion as for a dense SVD. Rather than sorting and storing all density matrices in terms of the labels of L and R, we find the blocks anew in every step from the zero pattern of $\Theta$. Each row and each column of $\Theta$ is a node of a graph, and each nonzero entry connects its row to its column. The blocks are the connected components of this graph, which we find with the routine \texttt{connected\_components} of SciPy, with entries below $10^{-13}$ of the largest one counted as zero. The method therefore also applies when the conservation is broken, but then with fewer and larger blocks.

\textit{Emission spectrum.} For Sec.~\ref{sec:spectrum}, the output field is stored over $1200\ps$ with $\dtw=0.2\ps$. Equation~\eqref{eq:SG1} is evaluated from the matrix $\langle b_i^\dagger b_j\rangle$ of all bin pairs, the discrete version of $\dtw\,G^{(1)}(t_i,t_j)$, which is obtained in a single sweep over the stored state; evolution and spectrum take about two minutes on one core.

\textit{Photon-number distribution of a temporal mode.} In the time-bin basis, a temporal mode with mode function $u(t)$ has the annihilation operator $A=\sqrt{\dtw}\sum_i u^*(t_i)\,b_i$. Rather than computing the moments in Eq.~\eqref{eq:F} one correlation function at a time, we obtain all of them from the normally ordered characteristic function~\cite{Cahill1969a,Cahill1969b}
\begin{equation}
  \chi(\lambda)=\langle{:}e^{\lambda A^\dagger-\lambda^*A}{:}\rangle=\sum_{j,k}\frac{\lambda^j(-\lambda^*)^k}{j!\,k!}\expval{A^{\dagger j}A^k}.
  \label{eq:chi}
\end{equation}
Since $A$ is a sum over bins, the normally ordered exponential $e^{\lambda A^\dagger}e^{-\lambda^*A}$ factorizes into a product of local operators, one per bin. A single sweep over the stored state therefore gives $\chi(\lambda)$ for many values of $\lambda$ at once, and from these values we obtain the moments of all orders. Since the field holds at most $N$ photons, the sum in Eq.~\eqref{eq:chi} stops at $j,k=N$. As an example, we consider $N=2$, where Eq.~\eqref{eq:chi} contains the nine terms with $j,k\in\{0,1,2\}$. For $\lambda=re^{i\theta}$, the term with $j$ and $k$ carries the phase $e^{i(j-k)\theta}$. If we average $\chi(\lambda)$ over the three phases $\theta=0$, $2\pi/3$ and $4\pi/3$, all terms with $j\neq k$ drop out, since the average of $e^{i(j-k)\theta}$ vanishes for $j-k=\pm1,\pm2$. What remains is
\begin{equation}
  \bar\chi(r)=\expval{1}-r^2\expval{A^\dagger A}+\frac{r^4}{4}\expval{A^{\dagger2}A^2},
  \label{eq:chibar}
\end{equation}
where $\expval{1}$ is the trace of the state. Evaluating $\bar\chi(r)$ at three radii gives three linear equations for these three moments. In general, averaging over $N+1$ equally spaced phases leaves a polynomial of degree $N$ in $r^2$, whose coefficients are the moments $\expval{A^{\dagger k}A^k}$, and $N+1$ radii determine all of them. With these $(N+1)^2$ values of $\lambda$ in one sweep, we thus obtain the moments of all orders, and with them $p(n)$ from Eq.~\eqref{eq:F}, instead of evaluating one $k$-photon correlation function after the other. This takes minutes without phonons, even for $N=8$, and about $25$\,min for $N=6$ with the exact bath.

\textit{Indistinguishability.} To see that Eq.~\eqref{eq:I} is the purity of the one-photon state, we write the reduced state of a single photon in the output field, with the emitter and the phonons traced out, as $\rho_1=\int\!dt\int\!dt'\,\rho_1(t,t')\,b^\dagger(t)\ket{0}\bra{0}b(t')$, where $\rho_1(t',t)=\rho_1(t,t')^*$ and $\int\!dt\,\rho_1(t,t)=1$. Since $b(t')b^\dagger(t'')\ket{0}=\delta(t'-t'')\ket{0}$, Eq.~\eqref{eq:G1} gives
\begin{align}
  G^{(1)}(t,t')&=\Tr\!\left[\rho_1b^\dagger(t)b(t')\right]\nonumber\\
  &=\bra{0}b(t')\rho_1b^\dagger(t)\ket{0}=\rho_1(t',t).
  \label{eq:G1rho}
\end{align}
The denominator of Eq.~\eqref{eq:I} is thus $(\Tr\rho_1)^2=1$, and the numerator is $\int\!dt\int\!dt'\,\rho_1(t,t')\rho_1(t',t)=\Tr\rho_1^2$. For two independent photons in the state $\rho_1$ on a balanced beam splitter, the coincidence probability is $(1-\Tr\rho_1^2)/2$, so $\Tr\rho_1^2$ is also the visibility of the Hong--Ou--Mandel dip~\cite{Mosley2008PRL}. Since the output field is stored as a vectorized density matrix, its purity is the squared norm of that vector, $\Tr\rho^2=\sum_{ij}|\rho_{ij}|^2$, a single contraction of the MPS, which we accumulate during the evolution.

\textit{Optimal width.} We scan $\sigma$ in steps of $0.025\,\tau_\pi$ (for the exact bath, $0.05\,\tau_\pi$ at $4$\,K and $0.1\,\tau_\pi$ at $20$\,K; for the ZPL-loss model at $20$\,K, $0.05\,\tau_\pi$) and locate the maximum of $F_{N-1}$ with a parabola through the best three widths.

\section{Convergence and cost}
\label{app:convergence}
\textit{Bond cap.} The most important convergence parameter is the bond cap $\chi$, the largest bond dimension of the waveguide MPS. The bond next to the emitter must be able to hold all $\dsys^2\daux$ states of the emitter and its phonon memory, so we always choose $\chi\ge\dsys^2\daux$. This ensures that the truncation of this bond does not cut into the phonon memory itself. We check the truncation in every run through the trace of the reduced emitter state, since the exact evolution preserves the trace while a truncation does not. The trace error $\max_t|\Tr\rho_s(t)-1|$ stays below $10^{-3}$ in all results of Secs.~\ref{sec:spectrum}--\ref{sec:subtraction}. For the subtraction runs with phonons and $N=5$ and $6$, we use $\chi=4096$, which is never reached, since the largest bond of the output chain stays below $3100$. With $\chi=768$ and $1024$ instead, the trace error grows to $2\times10^{-2}$, which shows that it detects a bond that is too small.

\textit{Process tensor.} The trace error measures the truncation of the waveguide MPS, but it does not detect an inaccurate process tensor, since a compression error of $f$ gives a trace-preserving but wrong channel. Instead, the emission spectrum of Sec.~\ref{sec:spectrum} provides this check. The spectrum is the Fourier transform of the phonon correlation function $G(\tau)$, Eq.~\eqref{eq:spectrum}, so its agreement with the analytic result in Fig.~\ref{fig:spectrum} shows that the fused network reproduces both the decay of $G(\tau)$, which gives the SB, and its plateau $\avB^2$, which gives the weight of the ZPL. Without the waveguide, the coherence of the emitter decays in the same way, $|\rho_{eg}(t)|=|G(t)|\,|\rho_{eg}(0)|$, and we have checked directly for each process tensor that it saturates at $\avB^2$.

\textit{Bin cutoff.} The second convergence parameter of the waveguide MPS is the bin cutoff $d_t$, which limits the number of photons in each time bin to $d_t-1$. Since the bins are much shorter than the pulses, a single bin rarely holds more than one or two photons, so $d_t$ can be chosen far below $N+1$, which strongly reduces the cost of multi-photon pulses. To estimate the neglected part of the state, we note that each of the $N$ photons of a Fock pulse is found in bin $i$ with the probability $q_i=|\xi(t_i)|^2\dtw$, independently of the others. For $q_i\ll1$, the probability that bin $i$ holds three photons is thus $\binom{N}{3}q_i^3$, and the sum over the bins is $\sum_iq_i^3\approx\dtw^2\int dt\,|\xi(t)|^6$. For the Gaussian envelope of Sec.~\ref{sec:subtraction}, $\xi(t)\propto e^{-(t-t_0)^2/(2\sigma^2)}$, with $\sigma\gg\dtw$, the weight of the components with three photons in the same bin is then
\begin{equation}
  w_3=\binom{N}{3}\frac{\dtw^2}{\sqrt3\,\pi\sigma^2}.
  \label{eq:dt3}
\end{equation}

This weight grows quickly with $N$, both through the binomial factor and because the pulse is shorter for larger $N$, since $\sigma\approx\tau_\pi\propto1/N$, Eq.~\eqref{eq:taupi}, and it reduces the accuracy of the simulation.
Table~\ref{tab:dt} compares the Fock fidelity error of the ideal emitter at $\sigma=\tau_\pi$ for $d_t=3$, $4$ and $5$. With $d_t=3$, the error grows quickly above $N=5$, in the same way as $w_3$, which shows that it is caused by the missing three-photon components. In contrast, going from $d_t=4$ to $d_t=5$ changes the fidelity error by at most $6\times10^{-4}$, and for $N=4$, going from $d_t=3$ to $d_t=5$ changes it by $3\times10^{-4}$. Both changes are far below the fidelity error of about $0.01$ with the exact bath, where we therefore use $d_t=3$ for $N\le4$ and $d_t=4$ above. Without phonons, the fidelity error is itself of the order of $10^{-3}$, so we use $d_t=\min(5,N+1)$ for the ideal emitter and the ZPL-loss model, where the runs are cheap.
In Fig.~\ref{fig:subtraction}(b--d), the widths of the coarse grid use $d_t=3$, which changes $1-F_{N-1}$ by at most $w_3$, small compared to the errors at these widths. With the mirror, the emitter starts in $\ket{e}$, the field holds a single photon, and $d_t=2$ is exact.

\begin{table}[t]
\caption{Bin-cutoff error. Fock fidelity error $1-F_{N-1}$ of the ideal emitter at $\sigma=\tau_\pi$ and $\dtw=0.5\ps$ for the bin cutoffs $d_t=3$, $4$, $5$, compared to the weight $w_3$ of three photons in one bin, Eq.~\eqref{eq:dt3}.\label{tab:dt}}
\begin{ruledtabular}
\begin{tabular}{ccccc}
$N$ & $w_3$ & $d_t=3$ & $d_t=4$ & $d_t=5$ \\
\hline
$4$ & $6.1\times10^{-4}$ & $3.1\times10^{-3}$ & -- & $2.8\times10^{-3}$\\
$5$ & $2.4\times10^{-3}$ & $3.1\times10^{-3}$ & $2.0\times10^{-3}$ & $2.0\times10^{-3}$\\
$6$ & $6.8\times10^{-3}$ & $5.2\times10^{-3}$ & $1.6\times10^{-3}$ & $1.5\times10^{-3}$\\
$7$ & $1.6\times10^{-2}$ & $1.1\times10^{-2}$ & $1.4\times10^{-3}$ & $1.2\times10^{-3}$\\
$8$ & $3.4\times10^{-2}$ & $2.2\times10^{-2}$ & $1.6\times10^{-3}$ & $1.0\times10^{-3}$\\
\end{tabular}
\end{ruledtabular}
\end{table}

\textit{Time step.} The waveguide step $\dtw=0.5\ps$ is not small compared to the phonon memory, $\nu_c\dtw=0.5$. To check that it does not affect the subtraction results, we have repeated the exact runs for $N=2$, $4$ and $6$ at $4$\,K near their optimal widths with $\dtw=0.2\ps$, and for $N=2$ also with $\dtw=0.1\ps$. This changes $F_{N-1}$ by at most $2\times10^{-4}$, far below the difference between the exact bath and the ZPL-loss model in Fig.~\ref{fig:subtraction}(f). In Fig.~\ref{fig:rule}, where the pulses are shorter, $\dtw$ is reduced in proportion to the pulse width, $\dtw=0.05\,\sigma$, but at most $0.25\ps$. Since the runs are cheaper for fewer photons, we have checked this choice for $N=4$, with the same rule for $\dtw$. We have repeated the three widths closest to the optimum at $\nu_c\tau_\pi=1.74$ and $0.99$, and the optimum at $\nu_c\tau_\pi=11.6$, at both temperatures with $\dtw$ reduced by a further factor of two to three. This increases $F_{N-1}$ by at most $8\times10^{-4}$, which is small compared to the total fidelity error.

\textit{Cost.} Table~\ref{tab:cost} summarizes the cost of representative runs. Because of the block structure of the SVD, the simulations are cheap. With phonons, the time evolution takes from seconds for a single photon to about $20$\,min for six photons on a single core, so that the many runs behind Secs.~\ref{sec:feedback} and \ref{sec:subtraction} are feasible on a modest cluster. Since the emitted light becomes correlated with the phonon memory through the emitter, the phonons also enlarge the bonds of the output chain. For a six-photon pulse, the largest bond grows from $144$ without phonons to more than $2000$ with phonons.

\begin{table}[t]
\caption{Cost of representative runs (time evolution only, one core of an Intel Xeon Gold 6226R node at $2.9$\,GHz). Fock pulses of width $\tau_\pi$, Eq.~\eqref{eq:taupi}, at $4$\,K, with $d_t=3$ for $N\le4$ and $d_t=4$ above ($d_t=5$ for $N=8$ without phonons). Mirror: emitter initially in $\ket{e}$, $\nu_c\tau=3$, $20$\,K, $400\ps$ of emission with $\dtw=0.1\ps$. The trace error $\max_t|\Tr\rho_s(t)-1|$ measures the truncation of the waveguide MPS.
\label{tab:cost}}
\begin{ruledtabular}
\begin{tabular}{lccc}
run & $\daux$ & trace err. & wall time \\
\hline
$N=1$ & 19 & $1.3\times10^{-4}$ & 15\,s\\
$N=2$ & 19 & $7.0\times10^{-5}$ & 1.6\,min\\
$N=4$ & 19 & $1.5\times10^{-4}$ & 4.4\,min\\
$N=5$ & 19 & $9.0\times10^{-5}$ & 11\,min\\
$N=6$ & 19 & $1.6\times10^{-4}$ & 17\,min\\
$N=8$, no phonons & 1 & $5.5\times10^{-7}$ & 26\,s\\
mirror, $20$\,K & 23 & $7\times10^{-6}$ & 30\,min\\
\end{tabular}
\end{ruledtabular}
\end{table}

\bibliography{references,refs-extra}
\end{document}